\documentclass[onecolumn]{IEEEtran}
\usepackage{amsmath,amsfonts}
\usepackage{algorithmic}
\usepackage{algorithm}
\usepackage{array}
\usepackage[caption=false,font=normalsize,labelfont=sf,textfont=sf]{subfig}
\usepackage{textcomp}
\usepackage{stfloats}
\usepackage{url}
\usepackage{verbatim}
\usepackage{graphicx}
\usepackage{cite}
\usepackage{amssymb,mathtools}

\usepackage{booktabs}
\usepackage[hidelinks]{hyperref}
\newtheorem{theorem}{Theorem}
\newtheorem{lemma}{Lemma}
\newtheorem{proposition}{Proposition}
\newtheorem{corollary}{Corollary}

\newenvironment{proof}[1][Proof]{\begin{IEEEproof}[#1]}{\end{IEEEproof}}
\newcommand{\F}{\mathbb F_2}
\newcommand{\wt}{\operatorname{wt}}
\newcommand{\wtb}{\operatorname{wt}_{\mathrm{blk}}}
\newcommand{\rank}{\operatorname{rank}}
\newcommand{\supp}{\operatorname{supp}}

\newcommand{\ellxor}{\ell_{\oplus}}
\newcommand{\Ecoords}{\mathcal E}
\newcommand{\Fclasses}{\mathcal F}
\newcommand{\Pclasses}{\mathcal P}
\newcommand{\Lset}{\mathcal L}
\newcommand{\dI}{d_{\mathrm I}}
\newcommand{\dII}{d_{\mathrm{II}}}
\newcommand{\dC}{d_{\mathrm C}}
\newcommand{\dIII}{d_{\mathrm{III}}}
\newcommand{\floor}[1]{\left\lfloor#1\right\rfloor}
\newcommand{\ceil}[1]{\left\lceil#1\right\rceil}

\newcommand{\vv}[1]{\boldsymbol{#1}}
\begin{document}

\title{Bounds on the Binary Addition Sequence Length of Block MDS Matrices}

\author{Jianhua~Wang, Chunhuan~Zhao, Zhen~Liu, and Siwei~Sun%
\thanks{Corresponding author: Siwei Sun.}%
\thanks{Jianhua Wang and Siwei Sun are with the School of Cryptology, University of Chinese Academy of Sciences, Beijing, China (e-mail: \mbox{wangjianhua@ucas.ac.cn}; \mbox{sunsiwei@ucas.ac.cn}).}%
\thanks{Chunhuan Zhao is with Tsinghua University, Beijing, China (e-mail: \mbox{zhaochunhuan@outlook.com}).}\thanks{Zhen Liu is with the School of Cyber Science and Technology, Key Laboratory of Intelligent Sensing System and Security, Ministry of Education, Hubei University, Wuhan, China (e-mail: \mbox{liuzhen@hubu.edu.cn}).}}

\maketitle

\begin{abstract}
Binary addition sequence length measures the two-input XOR-gate count in combinational realizations of MDS array-code encoders and cryptographic diffusion layers. We study its joint minimum $f_{\oplus}(s,k)$ over all $s\times s$ maximum distance separable (MDS) block matrices with arbitrary $k\times k$ binary blocks and all addition sequences representing them, allowing unrestricted reuse of computed sums. For lower bounds, we write the defining equations of a shortest sequence as a linear system. Setting the auxiliary forms to zero partitions the input and output coordinates into classes, and the MDS property determines the minimum size of every class whose common value remains free. We then construct weighted auxiliary assignments satisfying the coordinate-pair equations and process them until all remaining relations hold. The MDS property bounds the required coordinate weight from below, while occurrences in the defining equations bound the same quantity from above. Refining this comparison for the individual coordinate classes gives a finite family of necessary counting inequalities. We prove $f_{\oplus}(4,k)\ge\lceil(36k+8)/5\rceil$ for $k\ge4$ and $f_{\oplus}(s,k)\ge\lceil9s^2k/[4(s+1)]\rceil$ for $s\ge5$. For $s=4,\ldots,8$, the refined lower bounds are $31,41,51,60,69$ when $k=4$ and $60,82,101,119,138$ when $k=8$. We also give upper bounds $102,129,206,166$ for $(s,k)=(5,8),(7,4),(7,8),(8,4)$, respectively.
\end{abstract}

\begin{IEEEkeywords}
Binary addition sequences, block MDS matrices, XOR complexity.
\end{IEEEkeywords}

\section{Introduction}
\IEEEPARstart{B}{inary} linear maps are core components of erasure-code encoders and the diffusion layers of symmetric cryptographic algorithms. In a maximum distance separable (MDS) array code, the original data can be recovered from any set of fragments equal in number to the data fragments, while generating parity fragments requires binary linear operations~\cite{plank2011}. In symmetric cryptography, MDS matrices spread differences and linear masks across the blocks of a diffusion layer~\cite{daemen2001}. The MDS property specifies the required recovery or diffusion capability, but it does not determine a unique binary matrix. In a combinational realization, each binary addition requires one two-input XOR gate, whereas a computed sum may be reused in several subsequent additions. Addition sequence length therefore equals the XOR-gate count in this model, and different MDS matrices can have substantially different implementation costs~\cite{kranz2017,xiang2020}. Jointly optimizing the matrix and its addition sequence determines the smallest XOR-gate count compatible with the MDS requirement. A lower bound on this joint minimum is consequently a hardware limit imposed by the MDS property itself and a benchmark for evaluating constructions.

Let $s,k\ge1$ and $n=sk$. An $s\times s$ block matrix with $k\times k$ binary blocks is called block MDS if every nonempty square block submatrix is invertible~\cite{venkateswarlu2022}, where the blocks need not represent multiplication in a common finite field. Write $\mathcal M_{s,k}$ for the set of these matrices. 
Write $\ellxor(A)$ for the minimum length of a binary addition sequence that obtains all output coordinate forms from the input coordinate forms. Each addition combines two available forms, and every obtained form remains available for later use. We study the joint minimum
\begin{equation}
f_{\oplus}(s,k)=\min_{A\in\mathcal M_{s,k}}\ellxor(A),
\label{eq:F}
\end{equation}
with $\min\varnothing=+\infty$. For $s\ge2$, feasibility requires $s\le2^k-1$~\cite{alderson2020}.

A block MDS matrix together with an addition sequence representing it gives an upper bound on $f_{\oplus}(s,k)$. A lower bound is more difficult because it must hold for every block MDS matrix and every representing sequence, including sequences that reuse intermediate sums across different output coordinates. This freedom distinguishes the present problem from restricted sequential and word-level XOR models, whose lower bounds do not automatically apply to $f_{\oplus}(s,k)$. We next compare these computation models and review the lower and upper bounds available in each of them.

\subsection{Related Work and Research Gap}\label{subsec:prior}

The optimization in~\eqref{eq:F} uses the general XOR (g-XOR) model. Starting from $x_1,\ldots,x_n$, each new form may use any two available forms:
\[
u_j=v_j+w_j,\qquad
v_j,w_j\in\{x_1,\ldots,x_n,u_1,\ldots,u_{j-1}\}.
\]
Sequential XOR (s-XOR) instead keeps only $n$ current forms and replaces one of them at each step:
\[
y_{i_j}^{(j)}
=y_{i_j}^{(j-1)}+y_{r_j}^{(j-1)},\qquad
y_i^{(j)}=y_i^{(j-1)}\quad(i\ne i_j).
\]
The final tuple must equal the output coordinates up to permutation~\cite{jean2017,xiang2020}. Sequential word XOR (sw-XOR) groups the current forms into $s$ blocks and restricts block mixing to updates of the form
\[
\boldsymbol{Y}_i\leftarrow
\boldsymbol{Y}_i+L\boldsymbol{Y}_r,
\qquad i\ne r,\quad L\in\mathrm{GL}(k,2).
\]
Block permutations and invertible maps within one block are also permitted, and the s-XOR costs of the block updates are added~\cite{wang2023,venkateswarlu2022}. Denote the two restricted minima by $\ell_{\mathrm{s}}(A)$ and $\ell_{\mathrm{sw}}(A)$. Since their permitted representations are successively more restrictive,
\[
\ell_{\oplus}(A)\le \ell_{\mathrm{s}}(A)\le \ell_{\mathrm{sw}}(A).
\]
All three models count binary coordinate additions; hence the coordinatewise sum of two $k$-bit blocks costs $k$ additions.

Previous work in the g-XOR model has mainly optimized the addition sequence of a prescribed matrix. For MDS array codes, Plank~\cite{plank2011} shows that generator-matrix density does not determine the minimum addition sequence length when intermediate sums may be shared.  For prescribed output forms, finding a shortest linear straight-line program is NP-hard in general~\cite{boyar2013}. Kranz et al.~\cite{kranz2017} optimize full binary representations of prescribed MDS maps and allow sums to be shared across coefficient multiplications.

Allowing the matrix to vary leads to the joint optimization in~\eqref{eq:F}. Duval and Leurent~\cite{duval2018} search for short defining sequences whose resulting matrices satisfy the MDS condition. Wu et al.~\cite{wu2013} construct recursive block-MDS maps from word-oriented LFSRs; their seven-word, four-bit construction yields a $210$-addition binary sequence when unfolded. Sajadieh and Mousavi~\cite{sajadieh2021} construct products of sparse matrices associated with generalized Feistel structures. He et al.~\cite{he2025} combine matrix decomposition, symbolic computation, and coefficient selection, and their comparison table also records the $210$-addition seven-word construction. These methods provide feasible matrix--sequence pairs and therefore upper bounds on the joint minimum, but they do not provide a lower bound that holds for every such pair.

Cui et al.~\cite{cui2026} consider a closely related joint optimization over an unpartitioned invertible binary matrix $M\in\F^{n\times n}$ and a g-XOR circuit representing it.  They constrain both bit-level branch numbers
\[
\begin{aligned}
\mathcal B_{\mathrm d}(M)
&=\min_{\vv x\ne\vv0}\{\wt(\vv x)+\wt(M\vv x)\},\\
\mathcal B_{\mathrm l}(M)
&=\min_{\vv x\ne\vv0}\{\wt(\vv x)+\wt(M^T\vv x)\},
\end{aligned}
\]
and may additionally prescribe the circuit depth.  Using an STP-based exhaustive model, they prove that the joint g-XOR minima are $6$, $9$, and $12$ for $n=4,6,8$, respectively, when both branch numbers are at least four; they also search larger binary matrices under higher branch-number and minimum-depth requirements.  Their matrices have no block partition: the two branch numbers use ordinary bit weight, whereas our block-MDS condition uses the support of $k$-bit blocks and is equivalent to nonsingularity of every square block submatrix.  Thus their exact small-dimensional solver results and our block-parameter lower bounds address complementary instances of joint matrix--sequence optimization.

Results in the restricted models address different minima. In the s-XOR model, Jean et al.~\cite{jean2017} obtain optimal representations of small maps by meet-in-the-middle search. K\"olsch~\cite{koelsch2019} characterizes finite-field multiplication maps having sequential XOR count two when the basis may be chosen, and Xiang et al.~\cite{xiang2020} optimize prescribed binary matrices through elementary-matrix decompositions and algebraic rewriting. Wang et al.~\cite{wang2023} introduced the sw-XOR model, constructed $4\times4$ MDS matrices with costs $8k+3$ for $k=4,8$, and proved the general lower bound $8k+2$ over $\operatorname{GL}(k,2)$. Venkateswarlu et al.~\cite{venkateswarlu2022} subsequently closed this one-addition gap by proving the lower bound $8k+3$ for arbitrary $4\times4$ block MDS matrices over $\operatorname{GL}(k,2)$. The 35- and 67-addition constructions of Duval and Leurent~\cite{duval2018} attain the latter bound for $k=4$ and $k=8$, respectively; the corresponding lower bounds in the s-XOR and g-XOR models are left open in~\cite{venkateswarlu2022}.

Wang et al.~\cite{wang2022gw} introduced the word-oriented gw-XOR metric for $4\times4$ matrices over $\mathbb F_{2^k}$. Their representations alternate finite-field coefficient maps with Copy operations that create and reuse word registers; their path search produced 52 permutation-inequivalent classes, with binary instantiations requiring $35$ and $67$ XORs for $k=4$ and $k=8$, respectively. Every gw-XOR realization expands to a valid g-XOR sequence, but a general g-XOR sequence need not admit a gw-XOR representation. Thus gw-XOR constructions give g-XOR upper bounds after binary expansion, whereas gw-XOR lower bounds do not automatically lower-bound~\eqref{eq:F}.

Other works count operations on whole words rather than binary coordinate forms. Tian et al.~\cite{tian2026} prove that their implementation-tree capacity is at least $2s-1$ for an $s\times s$ MDS matrix with $s\ge3$; this quantity counts definitions combining two words after coefficient maps over the commutative ring of binary blocks considered there. Lee et al.~\cite{lee2026} represent a fan-in-two word computation by a directed acyclic graph whose internal nodes have the form $w_c=C_aw_a+C_bw_b$. Their cost is the number of such word-addition nodes; the fixed coefficient maps $C_a$ and $C_b$ are not charged separately. Their superconcentrator cut argument applies both to scalar coefficients over a field and to arbitrary $k\times k$ binary coefficient maps. It therefore gives lower bounds in a broad word-level model, but not directly in the bit-level g-XOR model, where the coefficient maps may require additions and their coordinate computations may be shared across nodes and block boundaries. Using the connection with totally invertible linear maps~\cite{drucker2024} and superconcentrator size bounds~\cite{lev1983}, they obtain word-addition lower bounds $8,12,16,20,23$ for $s=4,5,6,7,8$, respectively.

Constructions in the restricted or word-level models yield g-XOR upper bounds once every operation, including each coefficient map, is expanded into binary additions. Their lower bounds do not transfer in the same way. A general addition sequence may share individual coordinates across block boundaries and need not decompose into sequential or word-level operations. Consequently, lower bounds in the s-XOR and sw-XOR models, as well as word-addition lower bounds multiplied by $k$, do not automatically apply to the g-XOR minimum \(f_{\oplus}(s,k)\) defined in~\eqref{eq:F}.

Several coding-theoretic lower-bound techniques are structurally related to our approach. Paturi and Pudl\'ak~\cite{paturi2006} use code distance and dual distance to bound dimensions of spaces generated by vectors with small supports; their complexity bounds include a depth hypothesis. Forney and Gluesing-Luerssen~\cite{forney2013} characterize minimal state spaces of cycle-free code representations through projections and shortened subcodes. G\'al et al.~\cite{gal2013} bound the size of bounded-depth representations by counting incidences. These results demonstrate how distance and low-support relations can constrain a representation, but they do not directly bound the number of binary additions in an unrestricted sequence.

Sergeev~\cite{sergeev2025} constructs an explicit family of $N\times N$ binary linear operators whose unrestricted additive complexity is $5N-o(N)$. This is an operator-specific lower bound; even if a particular operator were block MDS, it would not lower-bound the minimum over the entire family $\mathcal M_{s,k}$ in~\eqref{eq:F}.

Thus, existing g-XOR constructions provide upper bounds on the joint minimum, whereas the available lower bounds either concern more restricted representations, use a different counting unit, or impose additional structural assumptions. We are not aware of a prior nontrivial lower bound on the block-MDS joint minimum in~\eqref{eq:F} under the unrestricted g-XOR model. Our argument applies the MDS property directly to the defining equations of a shortest g-XOR sequence, permits arbitrary reuse of coordinate forms, and imposes no depth restriction. It first gives general closed-form lower bounds for $s=4$ and for all $s\ge5$, and then strengthens them for $s=5,\ldots,8$ and $k=4,8$ by retaining the sizes and representation counts of the individual coordinate classes.

\subsection{Main Results and Proof Strategy}

Table~\ref{tab:comparison} compares our lower bounds with prior constructive upper bounds and with the improved constructions given in this paper. Every number uses the g-XOR counting unit of~\eqref{eq:F}: one binary coordinate addition has cost one. A construction found in a more restricted representation class still gives a valid g-XOR upper bound because its defining sequence is admissible in the present model.

\begin{table*}[!t]
\caption{Comparison of lower and upper bounds on the joint g-XOR minimum $f_{\oplus}(s,k)$.}
\label{tab:comparison}
\centering\small
{\renewcommand{\arraystretch}{1.08}
\begin{tabular*}{\textwidth}{@{\extracolsep{\fill}}cc c c r c r@{}}
\toprule
$s$ & $k$ & Lower bound in this work
& \multicolumn{2}{c}{Prior upper bound}
& \multicolumn{2}{c}{Upper bound in this work}\\
\cmidrule(lr){4-5}\cmidrule(lr){6-7}
& & & Count & \multicolumn{1}{c}{Source}
& Count & \multicolumn{1}{c}{Location}\\
\midrule
4 & 4 & \textbf{31}  & 35  & \cite{duval2018} & -- &--\\
4 & 8 & \textbf{60}  & 67  & \cite{duval2018} & -- &--\\
\addlinespace[2pt]
5 & 4 & \textbf{41}  & 54  & \cite{lee2026,lee2026artifacts} & -- &--\\
5 & 8 & \textbf{82}  & 103 & \cite{lee2026,lee2026artifacts} & \textbf{102} & Sec.~\ref{subsec:upper-lift}\\
\addlinespace[2pt]
6 & 4 & \textbf{51}  & 90  & \cite{sajadieh2021} & -- &--\\
6 & 8 & \textbf{101} & 144 & \cite{lee2026,lee2026artifacts} & -- &--\\
\addlinespace[2pt]
7 & 4 & \textbf{60}  & 210 & \cite{wu2013,he2025} & \textbf{129} & Sec.~\ref{subsec:upper-border}\\
7 & 8 & \textbf{119} & 212 & \cite{lee2026,lee2026artifacts} & \textbf{206} & Sec.~\ref{subsec:upper-verification}\\
\addlinespace[2pt]
8 & 4 & \textbf{69}  & 170 & \cite{xiang2020} & \textbf{166} & Sec.~\ref{subsec:upper-border}\\
8 & 8 & \textbf{138} & 260 & \cite{sajadieh2021} & -- &--\\
\bottomrule
\end{tabular*}}
\vspace{2pt}

\parbox{0.96\textwidth}{\footnotesize All entries count binary coordinate additions. A dash means that this paper retains the prior upper bound.}
\end{table*}

The lower-bound proof proceeds from a uniform estimate to parameter-specific refinements. First, write the defining equations of a shortest sequence as a linear system, with one auxiliary variable for each computed form that is not an output. Setting all auxiliary variables to zero partitions the input and output coordinates into classes of equal values: some classes have freely chosen common values, while the remaining classes are forced to zero. The MDS property requires every free class to contain at least $s+1$ coordinates, and counting the defining equations controls the number of forced classes. Comparing these two counts gives the following baseline bound for every $s\ge4$:
\begin{equation}
 f_{\oplus}(s,k)\ge
 \left\lceil\frac{(2s+1)sk}{s+1}\right\rceil.
 \label{eq:intro-baseline}
\end{equation}

Second, instead of fixing all auxiliary variables to zero, we construct a weighted family satisfying the equations with two coordinate variables and process that family until the remaining relations also hold. For every surviving assignment, the MDS property bounds the total coordinate weight from below. Summing over the family gives a lower estimate for the aggregate coordinate weight, whereas counting auxiliary-variable occurrences in the defining equations gives an upper estimate for the same quantity. For $s\ge5$, this comparison applies to every possible pattern of relations among the auxiliary forms. A separate coefficient count in the full coordinate expressions treats $s=4$. Together they give the strongest general closed-form bounds proved here:
\begin{equation}
f_{\oplus}(s,k)\ge
\begin{cases}
\displaystyle\ceil{\frac{36k+8}{5}},&s=4,\ k\ge4,\\[2mm]
\displaystyle\ceil{\frac{9s^2k}{4(s+1)}},&s\ge5,\ k\ge1.
\end{cases}
\label{eq:intro-closed-form}
\end{equation}
The second branch is obtained by discarding nonnegative correction terms from the weighted inequality. Thus, it is uniform in $s$ and $k$, but it does not use all the information retained by the defining system.

Third, we retain the sizes of the individual coordinate classes instead of replacing every free class by its minimum size. For each fixed class, several attainable assignment families give lower bounds on the required coordinate weight. We take the strongest valid bound for that class, add the bounds over disjoint classes, and finally minimize over all class partitions allowed by the preceding identities. This gives one class-sensitive inequality comparing the minimum weight required by the MDS property with the maximum total contribution of the defining equations.

We specialize this inequality to the ten parameter pairs
\[
 (s,k)\in\{4,5,6,7,8\}\times\{4,8\}
\]
listed in Table~\ref{tab:comparison}. The closed-form four-block bound proves the two rows with $s=4$. For $s=5,6,7,8$, all remaining variables have explicit finite integer ranges. Substitution in the class-sensitive inequality excludes every smaller length shown in Section~\ref{sec:class-results}.

We also give the four explicit representations underlying the upper bounds attributed to sections of this paper in Table~\ref{tab:comparison}. Extending a matrix by one block row and one block column, followed by block-basis selection and sequence rewriting, gives $129$ and $166$ additions for $(s,k)=(7,4)$ and $(8,4)$, improving the prior counts $210$ and $170$, respectively~\cite{wu2013,he2025,xiang2020}. Applying the polynomial-minor criterion of Duval and Leurent~\cite{duval2018} to the five-block four-bit template of Lee et al.~\cite{lee2026,lee2026artifacts} gives $102$ additions for $(5,8)$; basis changes, transposition, and rewriting give $206$ additions for $(7,8)$. These improve the corresponding public counts of $103$ and $212$~\cite{lee2026artifacts}. Complete matrices and scalar addition sequences are provided in Appendix~\ref{app:upper-instances}.

\subsection{Organization}

The remainder of the paper is organized as follows. Section~\ref{sec:model} defines the g-XOR model and translates the MDS property into weight constraints on coordinate values and identities. Section~\ref{sec:baseline} derives the baseline bound from the defining equations, and Section~\ref{sec:values} characterizes the attainable auxiliary assignments. Section~\ref{sec:counting} derives the closed-form lower bounds, including the separate four-block argument. Section~\ref{sec:refinements} develops the occurrence and coordinate-class refinements. Section~\ref{sec:class-results} specializes the resulting class-sensitive inequality to the parameters in Table~\ref{tab:comparison}. Section~\ref{sec:upper} gives the upper-bound constructions and their verification, and Section~\ref{sec:conclusion} concludes with the remaining gaps and directions for further work.

\section{Addition Sequences and MDS Support Constraints}
\label{sec:model}

This section fixes the notation for the lower-bound proof and records the two consequences of the MDS property used throughout the paper: one constrains coordinate values at a nonzero input, and the other constrains identities among coordinate forms.

Let $A\in\mathcal M_{s,k}$ with $s\ge4$ and $n=sk$. The lemma below shows why $s+1$ is the relevant support threshold. Write $\wt$ for binary Hamming weight and $\wtb$ for the number of nonzero $k$-coordinate blocks.

Fix a shortest g-XOR sequence representing $A$:
\[
 (u_1,\ldots,u_c),\qquad u_j=v_j+w_j.
\]
Here each $v_j,w_j$ is an input form or a form $u_i$ with $i<j$, and every coordinate form of $A\vv x$ occurs among the inputs and the adjoined forms. All forms are over $\F$, and every available form may be reused. By the choice of the sequence,
\[
c=\ellxor(A).
\]

Denote the input and output coordinate forms by
\begin{equation}
\begin{aligned}
f_u(\vv x)&=x_u &&(1\le u\le n),\\
f_{n+u}(\vv x)&=(A\vv x)_u &&(1\le u\le n).
\end{aligned}
\label{eq:forms}
\end{equation}
For $1\le q\le s$, the $q$th input block consists of indices
$ (q-1)k+1,\ldots,qk$, and the $q$th output block consists of indices
$n+(q-1)k+1,\ldots,n+qk$. Thus the $2n$ forms in~\eqref{eq:forms} occupy $2s$ blocks of size $k$.

\begin{lemma}[MDS support constraints]\label{lem:distance}
For every $\vv x\ne\vv0$,
\begin{equation}
\wtb(\vv x)+\wtb(A\vv x)\ge s+1,
\qquad
\wt(\vv x)+\wt(A\vv x)\ge s+1.
\label{eq:value-support}
\end{equation}
If $\vv a,\vv b\in\F^n$ are not both zero and
\[
\sum_{u=1}^na_uf_u+\sum_{u=1}^nb_uf_{n+u}=0,
\]
then
\begin{equation}
\wtb(\vv a)+\wtb(\vv b)\ge s+1,
\qquad
\wt(\vv a)+\wt(\vv b)\ge s+1.
\label{eq:identity-support}
\end{equation}
\end{lemma}
\begin{proof}
Let $I$ be the set of indices of the nonzero input blocks of $\vv x$, and put $r=|I|\ge1$. If $A\vv x$ had at most $s-r$ nonzero blocks, at least $r$ output blocks would be zero. Choose $r$ such block indices and call their set $J$. Then
\[
A_{J,I}\vv x_I=\vv0.
\]
Here $A_{J,I}$ is the square block submatrix with block rows in $J$ and block columns in $I$. Since $\vv x_I\ne\vv0$, its invertibility gives a contradiction. Consequently,
\[
\wtb(\vv x)+\wtb(A\vv x)\ge s+1.
\]
Each nonzero block contains a nonzero coordinate, which proves~\eqref{eq:value-support}.

The coordinate identity holds for every input if and only if $\vv a=A^T\vv b$. Since $\vv a$ and $\vv b$ are not both zero, this equality implies $\vv b\ne\vv0$. Every square block submatrix of $A^T$ is the transpose of one of $A$, so $A^T$ is also block MDS. Applying the preceding block-support argument to $A^T$ and $\vv b$ gives
\[
\wtb(\vv a)+\wtb(\vv b)\ge s+1,
\]
and the corresponding binary-weight inequality follows. This proves~\eqref{eq:identity-support}.
\end{proof}

The two conclusions have different quantifiers. Equation~\eqref{eq:value-support} concerns coordinate values at each nonzero input, whereas~\eqref{eq:identity-support} concerns an identity valid for every input. Coordinate forms that vanish at one particular input do not, by themselves, give such an identity. Later, we apply the first constraint to solutions of the defining system and the second to coordinate identities obtained by adding defining equations.

\section{Defining Equations and the Baseline Lower Bound}
\label{sec:baseline}

We first rewrite a shortest addition sequence as an independent system of defining equations. We then set all auxiliary forms to zero. The resulting equations partition the input and output coordinates into two families. The MDS property gives a lower bound on the number of coordinates in the first family, whereas the number of defining equations gives an upper bound on the same quantity. Comparing the two bounds yields the baseline lower bound on the sequence length.

For the shortest sequence fixed in Section~\ref{sec:model}, no adjoined form is zero or repeats an earlier form. Moreover, every adjoined form is used, directly or through later definitions, to obtain at least one output coordinate; otherwise deleting all unused definitions would shorten the sequence.
Lemma~\ref{lem:distance} implies that the $2n$ coordinate forms are nonzero and pairwise distinct.
Exactly $n$ adjoined forms are therefore outputs; denote the other $c-n$ forms by $z_1,\ldots,z_{c-n}$.
We call these $z_i$ the auxiliary forms.

\subsection{Formal Variables and Actual Evaluations}

Each $f_u$ and $z_i$ is a linear function of the original input. When taking row ranks or adding defining equations, however, we regard the symbols $f_u,z_i$ as separate variables. This convention concerns the coefficient rows of the defining system and does not assert that the corresponding linear functions are independent.

The solution set of the full defining system is exactly
\[
\{(\vv f(\vv x),\vv z(\vv x)):\vv x\in\F^n\}.
\]
The input is arbitrary and the defining order uniquely determines all remaining variables, so this solution space has dimension $n$.

Each addition gives an equation on three distinct variables: its two summands are distinct, since equal summands would produce zero, and the newly adjoined form differs from all previously available forms by shortestness. An equation involving three coordinate forms would be a nonzero coordinate identity of weight three. Lemma~\ref{lem:distance} excludes such an identity because $s+1\ge5$.
The remaining equations have the forms
\begin{align}
\mathrm{I}:&\quad f_u+f_v+z_i=0,\label{eq:I}\\
\mathrm{II}:&\quad f_u+z_i+z_j=0,\label{eq:II}\\
\mathrm{III}:&\quad z_i+z_j+z_\ell=0.\label{eq:III}
\end{align}
The order of the terms does not change the type or the form adjoined at the corresponding step.

\begin{lemma}[Independence and Type~I uniqueness]\label{lem:independent}
As rows on the formal variables $f_u,z_i$, all $c$ defining equations are linearly independent.
Each auxiliary index occurs in at most one Type~I equation.
\end{lemma}
\begin{proof}
In any nonempty set of defining rows, consider the last definition. Its newly adjoined variable appears in none of the earlier rows, so its coefficient in the row sum is one.
Thus the row sum is nonzero.

If two Type~I equations contained the same $z_i$, their sum would eliminate the auxiliary variable.
The resulting coordinate coefficient vector is nonzero by row independence and has support at most four. It would therefore be a nonzero coordinate identity of weight at most four, contradicting Lemma~\ref{lem:distance} because $s+1\ge5$.
\end{proof}

\subsection{Setting All Auxiliary Values to Zero}

We now impose the attainable value $\vv z=\vv0$; the zero input is one input attaining it.
Type~I equations become $f_u=f_v$.
On $\{1,\ldots,2n\}$, take the smallest equivalence relation containing all these coordinate pairs.
Call its equivalence classes coordinate classes. They concern indices, independently of the values at any particular input.

Let $\Ecoords$ be the set of coordinate indices occurring in at least one Type~II equation. We call $u$ \emph{represented} if $u\in\Ecoords$, meaning that at least one Type~II equation defines $f_u$; otherwise $u$ is \emph{unrepresented}. A coordinate class is called \emph{free} if it is disjoint from $\Ecoords$ and \emph{pinned} otherwise. Let $\Fclasses$ and $\Pclasses$ denote the respective families of free and pinned classes.
Write the total number of coordinates in free classes as
\begin{equation}
n_{\mathrm F}=\sum_{H\in\Fclasses}|H|,\qquad
\sum_{H\in\Pclasses}|H|=2n-n_{\mathrm F}.
\label{eq:NG}
\end{equation}
Here $\Fclasses,\Pclasses$ are sets of classes, $|\Fclasses|,|\Pclasses|$ count classes, and $n_{\mathrm F}$ counts coordinates.
For example, one free class of size five contributes one to $|\Fclasses|$ and five to $n_{\mathrm F}$.

Define
\begin{equation}
m=\dim\{\vv x\in\F^n:z_i(\vv x)=0\text{ for every }i\}.
\label{eq:m-def}
\end{equation}
Thus $m$ is the dimension of the common zero space of the auxiliary forms $z_i$.

\begin{lemma}[The coordinate classes for $\vv z=\vv0$]\label{lem:N}
When $\vv z=\vv0$, every solution of the defining system is obtained by independently choosing one common value on each free class and assigning zero to every pinned class. Consequently,
\[
|\Fclasses|=m,
\qquad
|H|\ge s+1\quad(H\in\Fclasses),
\qquad
n_{\mathrm F}\ge(s+1)m.
\]
\end{lemma}
\begin{proof}
A Type~I equation requires the two coordinate values in that equation to be equal. Hence the coordinate value is constant on each coordinate class. A Type~II equation requires its coordinate value to be zero when $\vv z=\vv0$; therefore every pinned class has common value zero. Type~III equations are then automatically satisfied. Conversely, assigning an arbitrary common value to each free class and zero to each pinned class satisfies all three types of equations.

The resulting solution space has one free binary value for each free class and therefore has dimension $|\Fclasses|$. By the exact description of the full solution set above, the same space corresponds to the inputs for which every $z_i$ vanishes. Its dimension is $m$ by~\eqref{eq:m-def}, so $|\Fclasses|=m$.

For $H\in\Fclasses$, assign value one to $H$ and zero to every other class. This gives a nonzero coordinate evaluation whose support is exactly $H$. Lemma~\ref{lem:distance} gives $|H|\ge s+1$. Summing this inequality over the $m$ free classes yields $n_{\mathrm F}\ge(s+1)m$.
\end{proof}

We also need to record the possible linear identities among the auxiliary forms. Define
\begin{equation}
d=\dim\left\{\vv\lambda\in\F^{c-n}:
\sum_{i=1}^{c-n}\lambda_i z_i=0\right\},
\label{eq:d-def}
\end{equation}
where the equality is an identity valid for every input. The common zero space in~\eqref{eq:m-def} has dimension $m$, so the auxiliary forms span a space of dimension $n-m$. The linear map
\[
\vv\lambda\longmapsto\sum_{i=1}^{c-n}\lambda_i z_i
\]
has a domain of dimension $c-n$, an image of dimension $n-m$, and a kernel of dimension $d$. Rank--nullity therefore gives
\begin{equation}
d=(c-n)-(n-m)=c-2n+m.
\label{eq:md}
\end{equation}
Consequently, once $c$ is fixed, $m$ and $d$ determine each other:
\begin{equation}
\boxed{m=2n-c+d,\qquad c=2n-m+d.}
\label{eq:C}
\end{equation}
This identity is the link between the structural quantities $m,d$ and the addition sequence length $c$.

We now bound $n_{\mathrm F}$ in the opposite direction using only the number of defining equations. By Lemma~\ref{lem:independent}, there are at most $c-n$ Type~I equations. Starting from $2n$ singleton coordinate classes, each Type~I equation can reduce the number of classes by at most one. Hence the total number of coordinate classes is at least
\[
2n-(c-n)=3n-c.
\]
Exactly $m$ of these classes belong to $\Fclasses$, by Lemma~\ref{lem:N}. Therefore
\[
|\Pclasses|\ge3n-c-m=n-d,
\]
where the final equality follows from~\eqref{eq:C}. Every pinned class contains at least one coordinate, and hence
\[
2n-n_{\mathrm F}
=\sum_{H\in\Pclasses}|H|
\ge|\Pclasses|
\ge n-d.
\]
Equivalently, $n_{\mathrm F}\le n+d$. Combining this upper bound with Lemma~\ref{lem:N} and substituting $m=2n-c+d$ gives
\begin{equation}
(s+1)(2n-c+d)\le n_{\mathrm F}\le n+d.
\label{eq:two-counts}
\end{equation}

\begin{theorem}\label{thm:baseline}
For $A\in\mathcal M_{s,k}$ with $s\ge4$,
\begin{equation}
\boxed{\ellxor(A)\ge\ceil{\frac{(2s+1)sk}{s+1}}.}
\label{eq:baseline}
\end{equation}
\end{theorem}
\begin{proof}
The lower bound in~\eqref{eq:two-counts} cannot exceed its upper bound. Therefore
\[
(s+1)(2n-c+d)\le n+d.
\]
Rearranging gives
\[
(s+1)c\ge(2s+1)n+sd.
\]
Since $d\ge0$ and $n=sk$,
\[
c\ge\frac{(2s+1)sk}{s+1}.
\]
The result follows because $c$ is an integer.
\end{proof}

The following exact identity records where the baseline estimate can be strengthened. Using $c=2n-m+d$ and inserting $n_{\mathrm F}$ between the two coordinate estimates gives
\begin{equation}
\boxed{\begin{aligned}
(s+1)c-(2s+1)n={}&sd+(n_{\mathrm F}-(s+1)m)\\
&+(n+d-n_{\mathrm F}).
\end{aligned}}
\label{eq:excess}
\end{equation}
All three terms on the right are nonnegative. The first measures the dimension of the identities among the auxiliary forms. The second measures how far the free classes exceed their minimum total size $(s+1)m$. The third measures how far the coordinates in pinned classes exceed the minimum implied by the number of pinned classes. The later sections strengthen these three restrictions and return to $c$ through~\eqref{eq:C}.

\section{Attainable Auxiliary Values and Coordinate Recovery}
\label{sec:values}

The baseline uses only $\vv z=\vv0$. To obtain stronger weight constraints, we must answer three questions: which nonzero auxiliary vectors $\vv z$ are attained by actual inputs, how the corresponding coordinate vector $\vv f$ is recovered, and which defining equations restrict the attainable values.

We first eliminate the coordinate variables and obtain a matrix $R$ whose kernel is exactly the set of attainable auxiliary vectors. We then recover $\vv f$ from $\vv z$ and finally decompose the rows of $R$ according to their defining equations.

\subsection{Eliminating Coordinate Variables}

Each defining equation has a coordinate coefficient row in $\F^{2n}$ and an auxiliary coefficient row in $\F^{c-n}$.
Within a coordinate class $H$, the coordinate rows of the Type~I equations span
\[
\left\{\vv w\in\F^{2n}:\supp(\vv w)\subseteq H,\ 
\sum_{u\in H}w_u=0\right\}.
\]
To see this, take $u,v\in H$. By the definition of a coordinate class, there is a sequence
\[
u=u_0,u_1,\ldots,u_q=v
\]
such that each consecutive pair $u_{j-1},u_j$ occurs in a Type~I equation. Let $\vv e_u$ denote the unit vector at coordinate $u$. Summing the coordinate rows of these equations gives $\vv e_u+\vv e_v$. Consequently, for any fixed $r\in H$, the $|H|-1$ vectors
\[
\{\vv e_u+\vv e_r:u\in H\setminus\{r\}\}
\]
form a basis of the displayed even-weight space.

In each class $H$, select $|H|-1$ Type~I equations with independent coordinate rows. For every $H\in\Pclasses$, choose $u_H\in H\cap\Ecoords$, call it the reference coordinate of $H$, and select one of its Type~II equations. The coordinate row of this additional equation is the unit vector $\vv e_{u_H}$, which lies outside the even-weight subspace.

In a free class, the selected Type~I rows span every coordinate row that can occur in that class. In a pinned class, the selected Type~I rows together with $\vv e_{u_H}$ span the full coordinate space supported on the class. Since different classes have disjoint supports, all selected coordinate rows are independent and every original coordinate row belongs to their span. Their number is
\begin{equation}
\begin{aligned}
\sum_{H\in\Fclasses\cup\Pclasses}(|H|-1)+|\Pclasses|
&=2n-(|\Fclasses|+|\Pclasses|)+|\Pclasses|\\
&=2n-m.
\end{aligned}
\label{eq:selected}
\end{equation}

Call every defining equation not selected above an \emph{unselected equation}. Thus an unselected Type~I equation is precisely a Type~I equation outside the selected independent set. The unselected equations consist of these remaining Type~I equations, all Type~II equations except the one selected in each pinned class, and all Type~III equations. Their coordinate rows have the respective forms $\vv e_u+\vv e_v$, $\vv e_u$, and $\vv0$. In every case, the coordinate row is a unique combination of the selected coordinate rows.
Add that combination to the unselected equation to eliminate all of its coordinate variables and leave an equation involving only $\vv z$. These are invertible row operations on the full defining system. Define the remaining auxiliary coefficient rows to be the rows of $R$. Thus
\begin{equation}
R\vv z=\vv0.
\label{eq:R}
\end{equation}
Lemma~\ref{lem:independent} implies that the remaining rows are independent. Their number is
\[
c-(2n-m)=c-2n+m=d.
\]
Hence
\[
R\in\F^{d\times(c-n)},
\qquad
\rank(R)=d.
\]

\begin{lemma}[Attainable auxiliary vectors]\label{lem:attainable}
An auxiliary vector $\vv z$ is attained by an input if and only if $R\vv z=\vv0$.
\end{lemma}
\begin{proof}
Every actual evaluation satisfies the original defining equations and hence also the eliminated equations $R\vv z=\vv0$.

Conversely, suppose that $R\vv z=\vv0$. In each free class, choose the value of one coordinate arbitrarily; the selected Type~I equations then determine all other coordinates in that class. In each pinned class, the selected Type~II equation determines the reference coordinate $f_{u_H}$, after which the selected Type~I equations determine all remaining coordinates uniquely.

Consequently, the selected equations have exactly $2^m$ solutions in the coordinate variables, one for each choice of the $m$ free-class values. The equations $R\vv z=\vv0$ state precisely that every transformed unselected equation is also satisfied. Reversing the row operations therefore gives a solution of the full defining system. By the exact description of that solution set in Section~\ref{sec:baseline}, this solution is the evaluation produced by an actual input.
\end{proof}

Let $\vv e_i$ now denote the $i$th unit vector of $\F^{c-n}$. For every set of auxiliary indices $S$, Lemma~\ref{lem:attainable} gives the single criterion
\begin{equation}
\sum_{i\in S}\vv e_i\text{ is attainable}
\quad\Longleftrightarrow\quad
R\left(\sum_{i\in S}\vv e_i\right)=\vv0.
\label{eq:column-sum}
\end{equation}
In particular,
\begin{align}
\vv e_i\in\ker R&\iff R\vv e_i=\vv0,\label{eq:unit}\\
\vv e_i+\vv e_j\in\ker R&\iff R\vv e_i=R\vv e_j.\label{eq:pair}
\end{align}
If $d=0$, the matrix $R$ has no rows and every auxiliary vector is attainable. If $d=1$, every nonzero column equals one, so the sum of any two nonzero columns gives an attainable two-index assignment.

If $d=2$, the columns belong to
\[
\binom00,\quad\binom10,\quad\binom01,\quad\binom11.
\]
A zero column gives an attainable unit vector, equal columns give an attainable two-index vector, and three columns of the respective nonzero types $\binom10,\binom01,\binom11$ give an attainable three-index vector. All later auxiliary assignments are used only when the corresponding columns sum to zero as required by~\eqref{eq:column-sum}.

\subsection{Recovering the Coordinate Values}

For every represented coordinate $u\in\Ecoords$, fix one Type~II equation, using the equation already selected above when $u=u_H$. Write it as
\[
f_u+z_{i_u}+z_{j_u}=0,
\qquad
\psi_u(\vv z)=z_{i_u}+z_{j_u}.
\]
We call this the \emph{fixed Type~II equation at $u$} and call $\psi_u$ its \emph{fixed auxiliary pair}. For a pinned class $H$, the fixed pair $\psi_{u_H}$ at its reference coordinate is called the \emph{reference pair of $H$}. These terms always refer to the choices made here.

Fix $\vv z\in\ker R$. The Type~I equations are then consistent. Let $\vv\omega$ be a coordinate vector satisfying every Type~I equation
\[
\omega_u+\omega_w+z_i=0
\]
and normalized by $\omega_{u_H}=0$ in each pinned class. One common value remains free in each free class. Thus $\vv\omega$ records the coordinate values in free classes and the offsets from the reference coordinate in pinned classes.

The fixed Type~II equation at $u_H$ gives $f_{u_H}=\psi_{u_H}(\vv z)$. Hence the Type~I equations give $f_u=\omega_u+\psi_{u_H}(\vv z)$ throughout that pinned class.

If $u\in\Ecoords$, its own fixed Type~II equation also gives $f_u=\psi_u(\vv z)$. The relations $R\vv z=\vv0$ guarantee that these two expressions agree. Thus the full coordinate vector is
\begin{equation}
f_u=\begin{cases}
\omega_u,&u\in H,\ H\in\Fclasses,\\
\psi_u(\vv z),&u\in\Ecoords,\\
\omega_u+\psi_{u_H}(\vv z),&u\in H\setminus\Ecoords,\ H\in\Pclasses.
\end{cases}
\label{eq:recover}
\end{equation}
For a nonreference coordinate $u\in H\cap\Ecoords$, the consistency condition just used is
\begin{equation}
\psi_u(\vv z)+\psi_{u_H}(\vv z)+\omega_u=0.
\label{eq:nonreference-relation}
\end{equation}

\subsection{Decomposing the Remaining Relations}

Let $\Lset$ be the set of auxiliary indices occurring in Type~I equations, and take its complement within $\{1,\ldots,c-n\}$. Define
\[
t=|\Lset^c|.
\]
By Lemma~\ref{lem:independent}, each auxiliary index occurs in at most one Type~I equation, so the number of Type~I equations is exactly $c-n-t$. Let $\dIII$ be the number of Type~III equations. The number of Type~II equations is therefore
\begin{equation}
c-(c-n-t)-\dIII=n+t-\dIII.
\label{eq:IIcount}
\end{equation}

The rows remaining after coordinate elimination have four sources. In the following formulas, $H$ ranges over all coordinate classes. Define
\begin{align*}
\dI&=(c-n-t)-\sum_H(|H|-1),\\
\dII&=(n+t-\dIII)-|\Ecoords|,\\
\dC&=|\Ecoords|-|\Pclasses|
=\sum_{H\in\Pclasses}(|H\cap\Ecoords|-1).
\end{align*}
Thus $\dI$ counts the unselected Type~I equations; $\dII$ counts the Type~II equations left after retaining one fixed equation for every represented coordinate; $\dC$ counts the represented coordinates other than the reference coordinate of each pinned class; and $\dIII$ counts the Type~III equations. All four quantities are nonnegative integers. The subscript $\mathrm C$ denotes the class-consistency source.

Adding the four definitions and using~\eqref{eq:selected} gives
\begin{equation}
\boxed{\begin{aligned}
\dI+\dII+\dC+\dIII
&=c-\left(\sum_H(|H|-1)+|\Pclasses|\right)\\
&=c-(2n-m)=d.
\end{aligned}}
\label{eq:sources}
\end{equation}
The definition of $\dII$ also gives
\begin{equation}
|\Ecoords|=n+t-\dIII-\dII.
\label{eq:Ocount}
\end{equation}

The relation forms used later follow directly from the defining equations. If the fixed Type~II equation at $u$ is
\[
f_u+z_i+z_j=0
\]
and another Type~II equation at the same coordinate is
\[
f_u+z_p+z_q=0,
\]
their sum gives the $\dII$-type relation
\[
z_i+z_j+z_p+z_q=0.
\]
For a represented nonreference coordinate, the $\dC$-type relation is~\eqref{eq:nonreference-relation}. The $\dIII$ relations are the original Type~III equations, and the $\dI$ relations result from eliminating the coordinate parts of the unselected Type~I equations.

Row operations among these auxiliary relations may change the displayed rows of $R$, but preserve its row space, kernel, zero columns, and equal-column conditions. The next section estimates the four sources separately and returns to the sequence length through the counts of $n_{\mathrm F}$ and $t$.

\section{Closed-Form Lower Bounds}
\label{sec:counting}

Section~\ref{sec:values} characterizes the auxiliary vectors that can occur in an actual evaluation. We now use that characterization to prove two closed-form lower bounds. For $s\ge5$, a weighted family of attainable assignments gives a bound valid for every relation pattern. The case $s=4$ requires a separate coefficient count, preceded by the local estimates used in its proof.

\begin{theorem}\label{thm:weighted}
For $A\in\mathcal M_{s,k}$ with $s\ge5$, the counts of a shortest addition sequence satisfy
\begin{equation}
\boxed{\begin{aligned}
8(s+1)c-18sn\ge{}&8(s+1)\dI+(2s+4)\dII+(s+11)\dC\\
&+(4s+2)\dIII+2(s+2)t.
\end{aligned}}
\label{eq:weighted-c-full}
\end{equation}
In particular,
\begin{equation}
\boxed{\ellxor(A)\ge\ceil{\frac{9s^2k}{4(s+1)}}.}
\label{eq:weighted-uniform}
\end{equation}
\end{theorem}

The proof first bounds the number $n_{\mathrm F}$ of coordinates in free classes. It has three parts: construct weighted assignments satisfying Type~I, impose all remaining relations while bounding the loss, and compare the final distance requirement with the Type~II contribution. Substitution of $n_{\mathrm F}\ge (s+1)m$ and $m=2n-c+d$ will then give Theorem~\ref{thm:weighted}.

\subsection{The Counting Objective and Repeated Coordinates}
\label{subsec:counting-goal}

Recall that $m$ counts free classes, $d$ is the auxiliary identity dimension, and $n_{\mathrm F}$ counts coordinates in free classes.
Their connection with the desired length is
\[
c=2n-m+d,\qquad (s+1)m\le n_{\mathrm F}.
\]
For fixed $d$, an upper bound on $n_{\mathrm F}$ therefore bounds $m$ and gives a lower bound on $c$.
Our weight and occurrence comparisons first restrict $n_{\mathrm F}$ and return to $c$ through these two relations.

Occurrences in equations must be distinguished from weight in a coordinate vector.
Type~I and Type~II equations may share coordinates, and a coordinate may have several Type~II representations. Their coordinate counts cannot simply be added.

As before, $\Ecoords$ is the set of coordinates with a Type~II representation.
For $u\in\Ecoords$, use only the fixed expression $\psi_u(\vv z)$ of Section~\ref{sec:values}; recover the other coordinates through \eqref{eq:recover}.
For any assignment satisfying all defining equations, the full weight is exactly
\[
\begin{aligned}
\wt(\vv f)={}&\sum_{u\in\Ecoords}\psi_u(\vv z)
+\sum_{H\in\Fclasses}\sum_{u\in H}\omega_u\\
&+\sum_{H\in\Pclasses}\sum_{u\in H\setminus\Ecoords}
\bigl(\omega_u\mathbin\oplus\psi_{u_H}(\vv z)\bigr).
\end{aligned}
\]
Here $\oplus$ is binary addition of zero-one values and the outer sums are ordinary integer sums. The three coordinate sets are disjoint, so each position is counted once.

Put $\Ecoords^c=\{1,\ldots,2n\}\setminus\Ecoords$ and define
\[
\wt_{\Ecoords^c}(\vv\omega)=|\{u\notin\Ecoords:\omega_u=1\}|.
\]
Using $u\oplus v\le u+v$ gives
\begin{equation}
\wt(\vv f)\le\wt_{\Ecoords^c}(\vv\omega)
+\sum_{u\in\Ecoords}\psi_u(\vv z)
+\sum_{H\in\Pclasses}\sum_{u\in H\setminus\Ecoords}\psi_{u_H}(\vv z).
\label{eq:coordinate-contribution}
\end{equation}
The two contributions at one coordinate may cancel. Counting them separately therefore gives only an upper bound on weight.
When the same reference pair is used at different coordinates, those positions count separately; multiple Type~II representations at one coordinate do not create extra positions.

If $\vv f\ne\vv0$, the MDS property requires $\wt(\vv f)\ge s+1$, so the right side of \eqref{eq:coordinate-contribution} must also be at least $s+1$.
We first sum these requirements with weights. Section~\ref{sec:refinements} later adds a second condition, valid when $\dI=0$, by counting auxiliary occurrences in the original Type~II equations.

\subsection{Weighted Assignments Satisfying All Type~I Equations}
\label{sec:weighted}
\label{subsec:weighted-family}

Specify $\vv z,\vv\omega$ together and assign a positive rational weight $w$ to each nonzero pair $(\vv z,\vv\omega)$.
The pair $(\vv z,\vv\omega)$ satisfies all Type~I equations, and $\vv\omega$ vanishes at each pinned-class reference coordinate $u_H$. Other relations are not yet imposed, so distance cannot yet be applied.

Weights control each auxiliary variable's cumulative contribution across the assignments.
Maintaining $\sum w z_i\le1$ makes the total weight on which $z_i+z_j$ equals one at most two, without needing to calculate cancellations individually.

Start with the following family:
\begin{enumerate}
\item For each coordinate $u$ other than a pinned-class reference coordinate, let $\vv\omega$ be the unit vector at $u$. Determine each Type~I auxiliary value from its equation, set the other auxiliary values to zero, and assign weight $1/2$.
\item For each $i\in\Lset^c$, use $\vv z=\vv e_i$, $\vv\omega=\vv0$, with weight one.
\end{enumerate}
An auxiliary index occurs in at most one Type~I equation. These assignments therefore satisfy all Type~I equations, including those not selected for the independent system.
Thus the $\dI$ Type~I relations hold initially; this construction does not require $\dI=0$.

A Type~I index corresponds to two coordinates, each contributing at most $1/2$ through its unit assignment. A non-Type~I index has only its own auxiliary unit assignment.
Consequently,
\begin{equation}
\sum w z_i\le1,\qquad
\sum w \omega_u\le\frac12.
\label{eq:usage}
\end{equation}
Here and below, $\sum w(\cdot)$ ranges over the current finite assignment family. Each binary expression is evaluated first, then summed with ordinary rational weights.

For each nonzero attainable assignment, the $\vv\omega$ term in \eqref{eq:coordinate-contribution} accounts for part of the required weight $s+1$; the remaining amount must be supplied by the fixed Type~II pairs. We therefore track
\begin{equation}
\Phi=\sum w\bigl(s+1-\wt_{\Ecoords^c}(\vv\omega)\bigr).
\label{eq:potential}
\end{equation}
Once all assignments are attainable, $\Phi$ is a lower bound on the total weighted contribution required from the Type~II pairs. It is not an exact decomposition of coordinate weight, because the two terms at a coordinate may cancel.

Initially there are
$2n-|\Pclasses|=n-t+\dIII+\dII+\dC$ coordinate unit assignments, of which $2n-|\Ecoords|=n-t+\dIII+\dII$ lie in $\Ecoords^c$.
Each half-weight assignment in $\Ecoords^c$ contributes $s/2$ to $\Phi$; the other $\dC$ contribute $(s+1)/2$, and the $t$ auxiliary units in $\Lset^c$ contribute $s+1$ each. Thus
\begin{equation}
\boxed{\Phi_0=\frac{s}{2}(n-t+\dIII+\dII)+\frac{s+1}{2}\dC+(s+1)t.}
\label{eq:P0}
\end{equation}
We next impose the remaining auxiliary relations and bound the resulting loss.

\subsection{Imposing Relations and Bounding the Loss}
\label{subsec:weighted-relations}

For a binary linear function $\xi(\vv z,\vv\omega)$, consider its weighted one-count $\sum w\xi(\vv z,\vv\omega)$.
Take equal portions of weight $a$ from two distinct pairs and replace them by their binary sum with weight $a$.
The value of a binary linear function on the sum is at most the ordinary sum of its two values. This operation cannot increase any weighted one-count; deletion cannot increase it either.
Thus \eqref{eq:usage} and all previously imposed linear relations are preserved.

Apply this operation only to pairs violating the next relation. Two such pairs sum to an assignment satisfying it.
First merge identical pairs, so two distinct paired assignments have nonzero sum.
The full pair $(\vv z,\vv\omega)$ must be compared: zero auxiliary values with nonzero coordinates in free classes may still provide a useful nonzero assignment.

\begin{lemma}\label{lem:fractional}
Suppose the assignments to be processed have total weight $w_{\mathrm{tot}}$ and maximum individual weight $w_{\max}$.
Allowing rational splitting and pairing, the loss of total weight is at most
\[
\max(w_{\max},w_{\mathrm{tot}}/2).
\]
Under \eqref{eq:usage}, every nonzero assignment has weight at most one. Writing $w_{\mathrm{loss}}$ for the loss of total weight, we also have
\begin{equation}
w_{\mathrm{loss}}\le\min\{w_{\mathrm{tot}},\max(1,w_{\mathrm{tot}}/2)\}.
\label{eq:lossweight}
\end{equation}
\end{lemma}
\begin{proof}
If $w_{\max}>w_{\mathrm{tot}}/2$, pair every other assignment with the largest and delete its unpaired remainder.
The new total weight is $w_{\mathrm{tot}}-w_{\max}$, a loss of $w_{\max}$.

If $w_{\max}\le w_{\mathrm{tot}}/2$, all weight can be paired.
To see this exactly, arrange the weights as consecutive intervals on a circle of circumference $w_{\mathrm{tot}}$ and pair opposite points.
No interval has length exceeding $w_{\mathrm{tot}}/2$, so paired points belong to different assignments except at endpoints.
Subdividing intervals gives a finite rational pairing and new total weight $w_{\mathrm{tot}}/2$.

Finally, a nonzero pair has a nonzero component with cumulative use at most one, so its own weight is at most one.
Deleting the entire group loses $w_{\mathrm{tot}}$; taking the smaller bound gives \eqref{eq:lossweight}.
\end{proof}

If total weight decreases by $w_{\mathrm{loss}}$, the coordinate one-count subtracted in \eqref{eq:potential} cannot increase.
Thus $\Phi$ decreases by at most $(s+1) w_{\mathrm{loss}}$.
A Type~III row involves at most three auxiliary indices; an additional Type~II relation involves at most four; a nonreference relation has the form
\[
\psi_u(\vv z)+\psi_{u_H}(\vv z)+\omega_u=0.
\]
By \eqref{eq:usage}, the respective violating weights are at most $3,4,9/2$.
There are $\dIII$ Type~III relations, $\dII$ additional representations at the same coordinate, and $\dC$ nonreference relations.
Apply Lemma~\ref{lem:fractional} successively to obtain
\begin{equation}
\Phi_{\rm final}\ge \Phi_0-\frac{3(s+1)}{2}\dIII-2(s+1)\dII-\frac{9(s+1)}{4}\dC.
\label{eq:rawloss}
\end{equation}
The $\dI$ relations from Type~I equations already hold and incur no further loss.
This gives an explicit lower bound on the weighted requirement of attainable assignments in terms of $\Phi_0$ and the relation-source counts.

\subsection{Comparing Type~II Contributions with the Weight Requirement}
\label{subsec:weighted-comparison}

Once every relation holds, Lemma~\ref{lem:attainable} recovers each pair as a full evaluation at an actual input.
If all coordinates vanished, every auxiliary form would vanish, and \eqref{eq:recover} would force $\vv\omega=\vv0$, contrary to the pair being nonzero. Distance therefore applies to each final assignment.

Equation~\eqref{eq:coordinate-contribution} gives
\[
s+1-\wt_{\Ecoords^c}(\vv\omega)
\le\sum_{u\in\Ecoords}\psi_u(\vv z)
+\sum_{H\in\Pclasses}\sum_{u\in H\setminus\Ecoords}\psi_{u_H}(\vv z).
\]
After weighted summation, each pair on the right satisfies
\[
\sum w\,(z_i\mathbin\oplus z_j)
\le\sum w z_i+\sum w z_j\le2.
\]
The right side uses one pair for each of the $2n-n_{\mathrm F}$ coordinate positions in pinned classes.
Therefore
\begin{equation}
\Phi_{\rm final}\le2(2n-n_{\mathrm F}).
\label{eq:Pupper}
\end{equation}
This is a sum over coordinate positions, not over multiple definitions of the same coordinate.
Combining \eqref{eq:P0}, \eqref{eq:rawloss}, and \eqref{eq:Pupper} first gives
\begin{equation}
\boxed{\begin{aligned}
2(s+2)t+8n_{\mathrm F}\le{}&2(8-s)n+(4s+6)\dIII\\
&+(6s+8)\dII+7(s+1)\dC.
\end{aligned}}
\label{eq:weighted-raw}
\end{equation}
Neither disjoint relation supports nor $\dI=0$ are required.
We now also retain the reduction of coordinate one-counts during relation processing to strengthen the comparison.

\subsubsection{Simultaneous Reduction of Requirements and Contributions}

Equation~\eqref{eq:rawloss} tracks only the loss of total assignment weight.
If processing also decreases the one-count of a fixed pair, the right side of \eqref{eq:Pupper} decreases as well.
Accounting for both reductions improves the common count.

First consider an additional representation giving $\psi_u+\chi=0$, where $\chi$ is another Type~II pair at the same coordinate.
Separate violating assignments according to $\psi_u=0,1$, with respective weights $w_0,w_1$.
The first group has $\chi=1$ and the second $\psi_u=1$, so each has weight at most two.
Pair within each group. The processed portion then has $\psi_u=0$, and the fixed pair's one-count at coordinate $u$ decreases by exactly $w_1$.
Let $l_0,l_1$ be the losses of total weight in the two groups. The effective loss is at most
\begin{equation}
(s+1)(l_0+l_1)-w_1\le2s+1.
\label{eq:delta-effective}
\end{equation}
Indeed, $l_a\le\min(w_a,1)$ and
$\max_{0\le w\le2}\{(s+1)\min(w,1)-w\}=s$.

Next consider a nonreference relation $\psi_u+\psi_{u_H}+\omega_u=0$, again grouping by $\psi_u$.
Now $w_1\le2$ and $w_0\le5/2$.
If the respective weights with $\omega_u=1$ are $w_{0,1},w_{1,1}$, then $w_{0,1}+w_{1,1}\le1/2$.
Within the processed assignments, the initial one-count of $\psi_{u_H}$ is $w_0-w_{0,1}+w_{1,1}$; afterwards it is at most $w_{0,1}+w_{1,1}$.
In addition to the decrease $w_1$ for $\psi_u$, the reference pair therefore decreases by at least
$\max(0,w_0-1)$.

Apply \eqref{eq:lossweight} on $w_0\in[0,1],[1,2],[2,5/2]$. For $s\ge5$, this gives
\begin{equation}
(s+1)(l_0+l_1)-w_1-\max(0,w_0-1)
\le\frac{9s-1}{4}.
\label{eq:rho-effective}
\end{equation}
The underlying bound is $s+\max\{s+1,(5s-1)/4\}$. At $s=5$, the two alternatives in the maximum both equal six, so the effective loss is at most eleven.
The estimate does not require $s\ge6$.
A coordinate's fixed pair may decrease in several operations, but each charge uses only the difference between its value immediately before and after that operation.
These differences telescope, so the same reduction is not subtracted twice.

Consequently, for every $s\ge5$, \eqref{eq:weighted-raw} strengthens to
\begin{equation}
\boxed{\begin{aligned}
2(s+2)t+8n_{\mathrm F}\le{}&2(8-s)n+(4s+6)\dIII\\
&+(6s+4)\dII+(7s-3)\dC.
\end{aligned}}
\label{eq:weighted-effective}
\end{equation}
This jointly bounds $n_{\mathrm F},t$ for arbitrary $\dI$. Different relation sources have different coefficients because their effects on the same assignments and coordinate expressions differ.
We have not used the uniqueness of a Type~I neighbor, which requires $s\ge6$. Thus $s=5$ uses the same weighted argument.

\subsubsection{Eliminating Counts to Bound Addition Sequence Length}

Substitute $n_{\mathrm F}\ge (s+1)m$ and $m=2n-c+d$ into \eqref{eq:weighted-effective} to obtain
\[
\begin{aligned}
&8(s+1)(2n-c+d)+2(s+2)t\\
&\quad\le2(8-s)n+(4s+6)\dIII\\
&\qquad+(6s+4)\dII+(7s-3)\dC.
\end{aligned}
\]
Move the $c,n$ terms to the left and expand $d=\dI+\dII+\dC+\dIII$. Collecting the four relation-source coefficients gives
\[
\begin{aligned}
8(s+1)c-18sn\ge{}&8(s+1)\dI\\
&+\bigl(8(s+1)-(6s+4)\bigr)\dII\\
&+\bigl(8(s+1)-(7s-3)\bigr)\dC\\
&+\bigl(8(s+1)-(4s+6)\bigr)\dIII\\
&+2(s+2)t,
\end{aligned}
\]
which is exactly \eqref{eq:weighted-c-full}.

The connection with $c$ is now explicit: the weight count limits coordinates in free classes and hence the class count through $m=2n-c+d$.
Every term on the right is nonnegative for $s\ge5$. Dropping these terms and substituting $n=sk$ proves \eqref{eq:weighted-uniform} and Theorem~\ref{thm:weighted}. Retaining $\dI$ gives
\begin{equation}
\boxed{8(s+1)c-18sn\ge8(s+1)\dI,\qquad s\ge5.}
\label{eq:weighted-c-simple}
\end{equation}
Equation~\eqref{eq:weighted-c-simple} displays a length bound; \eqref{eq:weighted-effective} and \eqref{eq:weighted-c-full} retain the source information needed for subsequent integer exclusions.

\subsection{Local Estimates for One Coordinate Class}
\label{subsec:four-local}

The following estimates describe how one auxiliary unit propagates inside a coordinate class. They are used both in the four-block coefficient argument below and in the classwise correction of Section~\ref{subsec:classgain}. For $s\ge4$, put
\[
T_s=s(s+1)-\floor{(s+1)^2/4}.
\]

\subsubsection{Weight Supplied by One Auxiliary Unit in a Coordinate Class}
\label{sec:demands}

In a coordinate class $H$, let $K_H$ be the simple graph whose vertex set is $H$ and whose edges are the pairs $\{u,v\}$ occurring in the selected Type~I equations $f_u+f_v+z_i=0$.
The selected coordinate rows are independent, span the $(|H|-1)$-dimensional even-weight subspace on $H$, and number $|H|-1$. Hence $K_H$ is connected and acyclic.

Let $\mathcal I_H$ be the set of auxiliary indices labeling the edges of $K_H$.
Set $z_i=1$ for one $i\in\mathcal I_H$ and set the other selected auxiliary values to zero. Every edge other than the edge labeled by $i$ requires equal endpoint values, whereas that edge requires unequal endpoint values. Consequently, the two coordinate solutions are the indicator vectors of the two components obtained by deleting the edge labeled by $i$; they are complementary on $H$.
For $H\in\Fclasses$, choose the smaller-weight solution; for $H\in\Pclasses$, choose the solution vanishing at the reference coordinate.
Let $\sigma_i$ be the number of nonzero coordinates of this solution on $H$.

\begin{lemma}[Cut weights in the selected Type~I tree]\label{lem:cuts}
If $H\in\Fclasses$ and $|H|=l$, then
\begin{equation}
\begin{aligned}
|\{i:\sigma_i\ge a\}|&\le(l-2a+1)_+\quad(a\ge1),\\
\sum_i \sigma_i&\le\floor{l^2/4}.
\end{aligned}
\label{eq:cutcount}
\end{equation}
\end{lemma}
\begin{proof}
Suppose $q>0$ edges have $\sigma_i\ge a$. Deleting these edges from the tree $K_H$ produces $q+1$ nonempty components. Every component is incident with at least one deleted edge, and the $q$ deleted edges give $2q$ component incidences. Hence at least two components are incident with exactly one deleted edge.

Let $K$ be such a component and let $i$ label its unique incident deleted edge. The indicator vector of $K$ satisfies every retained edge equation and changes only the equation labeled by $i$. It is therefore one of the two solutions defining $\sigma_i$, so
\[
\sigma_i=\min(|K|,l-|K|)\ge a.
\]
The two components occurring exactly once each contain at least $a$ vertices, while the other $q-1$ components are nonempty. Thus $l\ge2a+q-1$.
Sum over integers $a\ge1$ to obtain the second inequality.
\end{proof}

\begin{corollary}[Anchor coordinate of a free class]
\label{cor:free-anchor}
For every free class $H$, the minimum-support solutions defining the numbers $\sigma_i$ may be chosen so that some coordinate $c_H\in H$ is zero in all of them. We call $c_H$ an \emph{anchor coordinate} of $H$.
\end{corollary}
\begin{proof}
Put $l=|H|$.
For each $i\in\mathcal I_H$ with $\sigma_i<l/2$, let $S_i\subset H$ be the support of that solution. The two bipartitions produced by deleting any two edges of a tree are compatible: at least one of their four intersections is empty. Since $|S_i|+|S_j|<l$, their complements intersect; hence $S_i$ and $S_j$ are either disjoint or one contains the other.

The inclusion-maximal sets among the $S_i$ are therefore disjoint. They cannot cover $H$: otherwise the sum of their indicator vectors would be the all-one vector, which every selected coordinate row maps to zero, whereas each indicator vector maps to a different auxiliary unit vector. Choose a coordinate outside their union. Every $S_i$ then avoids this coordinate. If $\sigma_i=l/2$, choose between the two complementary solutions so that the selected coordinate again has value zero.
\end{proof}

\subsubsection{Original Occurrences and Repeated Reference Pairs}

To compare the distance requirement with original Type~II equations, define two local counts:
\begin{itemize}
\item $o_i$: the number of original Type~II equations containing $z_i$, counting different representations at the same coordinate separately.
\item $r_i$: the number of additional uses of a reference pair $\psi_{u_H}$ at coordinates without a Type~II representation, namely
\[
r_i=\sum_{\substack{H\in\Pclasses\\z_i\text{ occurs in }\psi_{u_H}}}|H\setminus\Ecoords|.
\]
\end{itemize}
Thus $o_i$ counts original equations and $r_i$ counts repetition. A reference pair containing $z_i$ contributes three to $r_i$ if three other coordinates of its class lack a Type~II representation.

Suppose $\vv e_i\in\ker R$ and the Type~I part has coordinate weight $\sigma_i$.
By \eqref{eq:recover}, fixed pairs supply at most $o_i+r_i$ further nonzero positions. Lemma~\ref{lem:distance} gives
\begin{equation}
s+1\le\wt(\vv f)\le \sigma_i+o_i+r_i,
\qquad o_i+r_i\ge s+1-\sigma_i.
\label{eq:unitdemand}
\end{equation}
Choose the smaller-weight free class solution and set all other free classes to zero.
For $i\in\Lset^c$, the Type~I part can be zero, so $\sigma_i=0$ and $o_i+r_i\ge s+1$.
We use an upper bound because $o_i$ also counts additional equations not selected in \eqref{eq:recover}.

Summarize the weight requirement for a Type~I index by the baseline demand
\[
\theta_i=\max(1,s+1-\sigma_i).
\]
For $i\in\Lset^c$, set $\theta_i=s+1$. With auxiliary relations present, these demands require correction; not every unit is assumed attainable.
If $d=0$, there are no Type~III equations. Each auxiliary form must be used after its definition and occurs at most once in Type~I equations, so $o_i\ge1$. Then $\theta_i$ is indeed a necessary demand from the unit test and shortestness.

For a free class $H$, \eqref{eq:cutcount} implies
\begin{equation}
\sum_{i\in \mathcal I_H}\max(1,s+1-\sigma_i)\ge T_s+|H|-s-1.
\label{eq:free-demand}
\end{equation}
For general $|H|=l\ge s+1$, write the left side as
\[
(l-1)+\sum_{a=1}^{s-1}|\{i:\sigma_i\le a\}|.
\]
By Lemma~\ref{lem:cuts}, it is at least
$(l-1)+\sum_{a=1}^{s-1}\min(l-1,2a)$.
At $l=s+1$ this equals $T_s$, and each additional coordinate increases it by at least one.
Hence the total demand of all free classes is at least
\begin{equation}
\sum_{H\in\Fclasses}\sum_{i\in \mathcal I_H}\theta_i\ge n_{\mathrm F}+(T_s-s-1)m.
\label{eq:free-total}
\end{equation}
\subsubsection{Total Occurrences Supplied by Original Type~II Equations}

Keep $o_i,r_i$ as defined above, and let $q_i$ count Type~III equations containing $z_i$.
Each Type~II equation supplies two auxiliary occurrences and each Type~III equation supplies three. By \eqref{eq:IIcount},
\begin{equation}
\sum_i o_i=2(n+t-\dIII),\qquad\sum_i q_i=3\dIII.
\label{eq:ototal}
\end{equation}
Every auxiliary form occurs in its own definition and at least one later use; a Type~I equation supplies at most one occurrence. Therefore
\begin{equation}
o_i\ge\max\{0,2-\mathbf1_{\{i\in\Lset\}}-q_i\}.
\label{eq:omin}
\end{equation}

\subsubsection{Local Demand in a Pinned Class and Reference Repetition}

Before summing demands and occurrences, estimate the contribution of one pinned class.
Only its selected Type~I equations are used here; auxiliary relations are unrestricted.

Let $a=|H|-1$ count its nonreference coordinates.
For $i\in\mathcal I_H$, the unit solution is supported on the part not containing the reference coordinate after deleting its selected pair row.
These supports are disjoint or nested. A support of size $l$ contains $l-1$ selected rows and the deleted boundary row, so exactly $l$ indices have supports contained in it.
Order strict sub-supports first; the $j$th support then has size at most $j$.
The resulting baseline demand satisfies
\begin{equation}
\begin{aligned}
\sum_{i\in \mathcal I_H}\max(1,s+1-\sigma_i)&\ge f_{s+1}(a),\\
f_{s+1}(a)&=\sum_{j=1}^a\max(1,s+1-j).
\end{aligned}
\label{eq:pinned-demand}
\end{equation}
Attainability of these units has not been asserted. Later counts subtract the demand lost through auxiliary relations.

If the class has exactly one Type~II coordinate, then $|H\setminus\Ecoords|=a$.
Its reference pair has two indices, so truncating repetition at $s-1$ gives contribution at most $2\min(a,s-1)$.
Compare this with the local demand $f_{s+1}(a)$.

For every integer $a\ge0$,
\begin{equation}
f_{s+1}(a)-2\min(a,s-1)\ge a\qquad(s\ge4).
\label{eq:FB}
\end{equation}
For $1\le a\le s-1$, subtracting $a$ from the left side gives
$a(2s-5-a)/2\ge0$; for $a\ge s-1$, the difference is
$(s-1)(s-4)/2\ge0$.
At $a=0$ both sides are zero.

Summing $a=|H|-1$ over pinned classes yields
\begin{equation}
\sum_{H\in\Pclasses}(|H|-1)=n+d-t-n_{\mathrm F}-\dI.
\label{eq:pinned-selected-count}
\end{equation}
Indeed, there are $c-n-t-\dI$ selected Type~I rows, of which $n_{\mathrm F}-m$ lie in free classes; rearrange using \eqref{eq:C}.
Thus \eqref{eq:pinned-selected-count} gives the total contribution in \eqref{eq:FB}.

When the selected Type~I equations are solved outward from the reference coordinate $u_H$, an auxiliary index \emph{propagates} to a coordinate if it occurs in the resulting expression for that coordinate.

\begin{lemma}[Propagation counts in pinned classes]
\label{lem:pinned-propagation}
Suppose the selected Type~I equations in all pinned classes contain $p$ auxiliary indices. When the coordinate expressions are recovered from the reference coordinates, the numbers of coordinates to which these $p$ selected equations propagate can be ordered as
\[
\pi_1,\ldots,\pi_p,\qquad \pi_j\le j.
\]
Consequently, these equations contribute at most $p(p+1)/2$ auxiliary-coefficient occurrences before cancellation.
\end{lemma}
\begin{proof}
Use the selected-equation tree $K_H$, rooted at the reference coordinate $u_H$.

For a selected edge, delete that edge and let $\pi$ be the number of vertices in the component not containing $u_H$. Solving successively from $u_H$ shows that the auxiliary index on this edge is propagated once to exactly those $\pi$ coordinate expressions. Any cancellation with a fixed auxiliary pair can only reduce the final coefficient count.

Order all selected edges in the resulting rooted forest so that every descendant precedes its ancestors. An edge with a component of $\pi$ vertices has $\pi-1$ descendant edges, so its position $j$ in this order satisfies $\pi\le j$. Summing over the $p$ positions gives
\[
\sum_{j=1}^{p}\pi_j\le\sum_{j=1}^{p}j=\frac{p(p+1)}2.
\]
\end{proof}

\subsection{Four Blocks: Counting Coefficients of the Full Coordinate Expressions}
\label{sec:B5}

Equation~\eqref{eq:weighted-effective} requires $s\ge5$, whereas four-block MDS matrices have $s=4$.
We keep the attainable unit and pair tests, but compare upper and lower bounds on the total nonzero coefficients in one full coordinate expression.
Local counts first treat independent auxiliary forms; the remaining one-relation case uses the full expression.

\begin{theorem}\label{thm:B5}
For $A\in\mathcal M_{4,k}$ with $k\ge4$,
\begin{equation}
\boxed{\ellxor(A)\ge\ceil{\frac{36k+8}{5}}.}
\label{eq:B5bound}
\end{equation}
In particular, $f_{\oplus}(4,4)\ge31$ and $f_{\oplus}(4,8)\ge60$.
\end{theorem}
\begin{proof}
Let $c=\ellxor(A)$ and $n=4k\ge16$. Since $36k=9n$, it is enough to prove
\[
\Delta:=5c-9n\ge8.
\]
Define the two baseline excesses
\[
\Delta_{\mathrm F}:=n_{\mathrm F}-5m,
\qquad
\Delta_{\mathrm P}:=n+d-n_{\mathrm F}.
\]
Both are nonnegative, and \eqref{eq:excess} becomes
\begin{equation}
\Delta=4d+\Delta_{\mathrm F}+\Delta_{\mathrm P}.
\label{eq:B5-excess}
\end{equation}
We treat the three possible ranges of $d$.

\emph{Case 1: $d\ge2$.}
Equation~\eqref{eq:B5-excess} immediately gives $\Delta\ge8$.

\emph{Case 2: $d=0$.}
All four relation-source counts vanish, every auxiliary unit is attainable, and each pinned class has exactly one coordinate with a Type~II representation. Equation~\eqref{eq:omin} gives $o_i\ge1$ for Type~I indices and $o_i\ge2$ for all other indices. The corresponding demands satisfy $\theta_i\le4$ and $\theta_i=5$, respectively. Combining these facts with the unit test \eqref{eq:unitdemand} gives
\begin{equation}
\theta_i\le o_i+\min(r_i,3).
\label{eq:B5-truncated-demand}
\end{equation}
Moreover, every repeated reference pair contains two auxiliary indices, so
\begin{equation}
\sum_i\min(r_i,3)
\le2\sum_{H\in\Pclasses}\min(|H|-1,3).
\label{eq:B5-truncated-repetition}
\end{equation}

The three parts of the total demand can now be read separately. Since $T_4=14$, the free classes contribute at least
\[
n_{\mathrm F}+9m
\]
by \eqref{eq:free-total}. For a pinned class $H$, subtracting the largest repetition charge from its demand leaves at least $|H|-1$ by \eqref{eq:FB}. Finally, the $t$ indices in $\Lset^c$ contribute $5t$. The total supply is
\[
\sum_i o_i=2(n+t)
\]
by \eqref{eq:ototal}. Hence
\[
n_{\mathrm F}+9m+
\sum_{H\in\Pclasses}(|H|-1)+5t
\le2(n+t).
\]
Equation~\eqref{eq:pinned-selected-count} reduces the sum of the first and third terms to $n-t$, and therefore
\begin{equation}
n\ge9m+2t\ge9m.
\label{eq:B5-no-relation}
\end{equation}
Here $c=2n-m$, so $\Delta=n-5m$ and $m=(n-\Delta)/5$. Substituting this expression for $m$ into \eqref{eq:B5-no-relation} gives
\[
9\Delta\ge4n\ge64.
\]
Since $\Delta$ is an integer, $\Delta\ge8$.

\emph{Case 3: $d=1$.}
Suppose for contradiction that $\Delta\le7$. Equation~\eqref{eq:B5-excess} gives
\begin{equation}
4\le\Delta\le7,\qquad
\Delta_{\mathrm F}+\Delta_{\mathrm P}=\Delta-4,\qquad
m=\frac{n-\Delta}{5}+1>0.
\label{eq:B5small}
\end{equation}
Let $\mathcal S$ be the support of the unique auxiliary relation. A relation of weight one would make one auxiliary form zero, and a relation of weight two would make two distinct auxiliary forms equal. Both are impossible, so
\[
|\mathcal S|\ge3.
\]

We next bound $|\mathcal S|$ from above. By \eqref{eq:pinned-selected-count}, the total number of selected Type~I rows in pinned classes is
\[
\Delta_{\mathrm P}-t-\dI.
\]
The unique relation has one of the following four sources:
\begin{itemize}
\item A Type~III equation has support three, with $\dI=0$ and $\Delta_{\mathrm P}\ge t$.
\item An unselected Type~II equation uses at most four pair indices and the selected Type~I indices in its pinned class, giving support at most $4+\Delta_{\mathrm P}-t-\dI$.
\item An unselected Type~I equation in a pinned class gives support at most $1+\Delta_{\mathrm P}-t-\dI=\Delta_{\mathrm P}-t$, because then $\dI=1$.
\item An unselected Type~I equation in a free class gives support at most $5+\Delta_{\mathrm F}$; in this case $\Delta_{\mathrm P}\ge t+1$.
\end{itemize}
Consequently, every case satisfies
\begin{equation}
|\mathcal S|\le
4+\Delta_{\mathrm F}+\Delta_{\mathrm P}-t
=\Delta-t.
\label{eq:B5support}
\end{equation}

Choose in each free class the coordinate supplied by the construction following Lemma~\ref{lem:cuts}, and set its class value to zero. Solving the selected equations then gives
\[
\vv f=D\vv z,
\qquad
D\in\F^{2n\times(c-n)},
\]
for every auxiliary vector $\vv z$; this expression agrees with the actual coordinate vector whenever $\vv z\in\ker R$. Let $\vv d_i$ be column $i$ of $D$ and define
\[
W:=\sum_{i=1}^{c-n}\wt(\vv d_i).
\]
Thus $W$ is the total number of nonzero auxiliary coefficients in all $2n$ coordinate expressions. We derive a lower bound and an upper bound for this same quantity.

For $i\notin\mathcal S$, the unit vector $\vv e_i$ is attainable, so $\wt(\vv d_i)\ge5$. For distinct $i,j\in\mathcal S$, the pair $\vv e_i+\vv e_j$ is attainable and therefore
\[
\wt(\vv d_i)+\wt(\vv d_j)
\ge\wt(\vv d_i+\vv d_j)\ge5.
\]
Because $|\mathcal S|\ge3$, these pairwise inequalities imply
\[
\sum_{i\in\mathcal S}\wt(\vv d_i)\ge3|\mathcal S|-1.
\]
Indeed, if the minimum column weight is at least three, the claim is immediate; if the minimum is $a\le2$, every other column has weight at least $5-a$.
Using $5(c-n)=4n+\Delta$ and \eqref{eq:B5support}, we obtain the lower bound
\begin{equation}
W\ge5(c-n-|\mathcal S|)+3|\mathcal S|-1
\ge4n-\Delta+2t-1.
\label{eq:B5Zlower}
\end{equation}

For the upper bound, Lemma~\ref{lem:cuts} and the common-coordinate choice following it show that a free class $H$ contributes at most $\floor{|H|^2/4}$ nonzero coefficients. The free classes have total size $5m+\Delta_{\mathrm F}$ and individual size at least five. Since the increments of $\floor{l^2/4}$ are nondecreasing, their total contribution is at most
\[
6m+\floor{(5+\Delta_{\mathrm F})^2/4}-6.
\]

In pinned classes, the fixed Type~II pairs contribute at most two coefficients at each of the $2n-n_{\mathrm F}$ coordinates. Let $p$ be the number of selected Type~I rows in these classes. By \eqref{eq:pinned-selected-count},
\[
p=n+d-t-n_{\mathrm F}-\dI
=\Delta_{\mathrm P}-t-\dI\le\Delta_{\mathrm P}.
\]
Lemma~\ref{lem:pinned-propagation} bounds their propagated contribution by $p(p+1)/2$. Since $x(x+1)/2$ is nondecreasing for $x\ge0$, this is at most $\Delta_{\mathrm P}(\Delta_{\mathrm P}+1)/2$. Hence
\begin{align}
W&\le2(2n-n_{\mathrm F})
+\frac{\Delta_{\mathrm P}(\Delta_{\mathrm P}+1)}2\notag\\
&\quad+6m+\floor{(5+\Delta_{\mathrm F})^2/4}-6\notag\\
&\le\frac{16n-6\Delta}{5}-2+2\Delta_{\mathrm P}\notag\\
&\quad+\frac{\Delta_{\mathrm P}(\Delta_{\mathrm P}+1)}2\notag\\
&\quad+\floor{(5+\Delta_{\mathrm F})^2/4}.
\label{eq:B5Zupper}
\end{align}
Here we used $2n-n_{\mathrm F}=n-1+\Delta_{\mathrm P}$ and \eqref{eq:B5small}.

Comparing \eqref{eq:B5Zlower} and \eqref{eq:B5Zupper}, and then dropping the nonnegative term $2t$, gives
\begin{equation}
0\ge\frac{4n+\Delta}{5}+1-
\left[2\Delta_{\mathrm P}
+\frac{\Delta_{\mathrm P}(\Delta_{\mathrm P}+1)}2
+\floor{(5+\Delta_{\mathrm F})^2/4}\right].
\label{eq:B5last}
\end{equation}
For fixed $\Delta_{\mathrm F}+\Delta_{\mathrm P}=\Delta-4$, both terms inside the brackets have nondecreasing discrete increments. Their sum, viewed as a function of $\Delta_{\mathrm F}$, is therefore convex and attains its maximum at an endpoint. The conditions $4\mid n$ and $\Delta\equiv n\pmod5$ leave only the following four comparisons:
\[
\begin{array}{c|rrrr}
\Delta&4&5&6&7\\\hline
\text{Least allowed }n&24&20&16&32\\
\text{Maximum bracket}&6&9&13&18\\
\text{Minimum right side}&15&9&2&10
\end{array}
\]
Every entry in the last row is positive, contradicting \eqref{eq:B5last}. Thus $\Delta\ge8$ also when $d=1$, which proves the theorem.
\end{proof}

Together, Theorems~\ref{thm:weighted} and~\ref{thm:B5} give the closed-form bounds
\begin{equation}
f_{\oplus}(s,k)\ge
\begin{cases}
\displaystyle \ceil{\dfrac{36k+8}{5}},&s=4,\ k\ge4,\\[2mm]
\displaystyle \ceil{\dfrac{9s^2k}{4(s+1)}},&s\ge5,\ k\ge1.
\end{cases}
\label{eq:closed-form-summary}
\end{equation}
The next section retains the coordinate-class information discarded when these closed forms are obtained and thereby gives a stronger necessary inequality.

\section{Counting Refinements}
\label{sec:refinements}

The closed-form bounds discard the distribution of coordinate classes and several nonnegative terms. This section retains that information through two refinements. Their outputs are:
\begin{enumerate}
\item an occurrence inequality when $\dI=0$, namely \eqref{eq:shared-C-general};
\item the classwise correction $G_s(\vv{\kappa})$ to the weighted inequality, defined in \eqref{eq:Gs-definition}.
\end{enumerate}
Section~\ref{sec:class-results} applies these outputs to the same shortest representation.

\subsection{Occurrence Counting When \texorpdfstring{$\dI=0$}{dI=0}}
\label{sec:actual}

When $\dI=0$, every Type~I equation is among the selected independent rows. We recall only the local data needed here; the symbols in this paragraph are used only in this subsection. For a Type~I index $i$, $\sigma_i$ is the coordinate weight of its chosen local solution and $\theta_i=\max\{1,s+1-\sigma_i\}$ is its baseline demand. For every other auxiliary index, $\theta_i=s+1$. The integers $o_i$, $r_i$, and $q_i$ count, respectively, occurrences in original Type~II equations, repetitions through fixed reference pairs, and occurrences in Type~III equations. Finally,
\[
T_s=s(s+1)-\floor{(s+1)^2/4}
\]
is the free-class demand constant from Section~\ref{subsec:four-local}.

\subsubsection{Demand and Supply}

In this subsection only, let $\eta$ count nonsingleton pinned classes containing exactly one coordinate in $\Ecoords$.
The comparison will establish
\begin{align}
&2(n+t-\dIII)+3s\dIII+4(s-2)\dII+(4s-6)\dC\notag\\
&\qquad\ge n+d+(T_s-s-1)m+st+(s-3)\eta.
\label{eq:shared-count}
\end{align}
The right side is the total demand. The first term on the left is the supply from the Type~II equations; the remaining terms bound the demand that may be lost because auxiliary relations make some unit assignments unattainable. We now justify these two sides.

For $s\ge5$, the pinned-class estimate \eqref{eq:FB} can retain an additional contribution from each class counted by $\eta$:
\begin{equation}
f_{s+1}(a)-2\min(a,s-1)\ge a+(s-3)\mathbf1_{\{a>0\}}.
\label{eq:F6}
\end{equation}
For $1\le a\le s-1$, the difference after subtracting $a$ is a concave quadratic and is minimized at an endpoint.
The endpoint values are $s-3$ and $(s-1)(s-4)/2$; their difference is $(s-2)(s-5)/2\ge0$.
For $a\ge s-1$ the difference remains equal to the second endpoint, while $a=0$ gives zero.

This is the only change to the pinned-class demand. The rest of the argument controls how much of the unit-assignment demand can be lost.

\subsubsection{Loss Caused by Auxiliary Relations}
\label{subsec:shared}

\emph{Pair assignments.}

If columns $i,j$ of $R$ agree, \eqref{eq:pair} shows that $\vv e_i+\vv e_j$ is attainable. Add the two local Type~I solutions and recover the full coordinate vector by \eqref{eq:recover}. The MDS condition then gives
\begin{equation}
s+1\le\wt(\vv f)\le \sigma_i+\sigma_j+o_i+r_i+o_j+r_j.
\label{eq:pairdemand}
\end{equation}
Thus, even when neither unit vector is attainable, two indices represented by equal columns of $R$ cannot both have a large unmet demand. This pair estimate is the algebraic reason that a relation of small support can destroy only a bounded amount of demand.

\emph{Total deficit.}
Assume $s\ge5$ and $\dI=0$; the other three relation counts are arbitrary. We compare the baseline demand $\theta_i$ with the available supply
\begin{equation}
x_i=o_i+\min(r_i,s-1).
\label{eq:available-supply}
\end{equation}
The truncation is sufficient because no individual baseline demand exceeds $s+1$, while \eqref{eq:omin} supplies at least one occurrence whenever repetition is relevant.

In a pinned class with several Type~II coordinates, each nonreference relation is
\begin{equation}
\psi_u(\vv z)+\psi_{u_H}(\vv z)
+\sum_{i\in \mathcal I_{u,u_H}}z_i=0.
\label{eq:shared-row}
\end{equation}
where $\mathcal I_{u,u_H}$ consists of the selected Type~I indices used to eliminate between $u$ and $u_H$.

Let $\mathcal T$ contain the selected Type~I indices appearing in the relations \eqref{eq:shared-row} of pinned classes with at least two represented coordinates. For these indices retain only demand one; the class calculation below accounts for the rest. Thus define
\[
\widehat\theta_i=\begin{cases}
1,&i\in\mathcal T,\\
\theta_i,&i\notin\mathcal T,
\end{cases}
\]
and call $(\widehat\theta_i-x_i)_+$ the deficit at $i$. We partition these deficits into three groups: indices occurring in Type~III relations, indices in the fixed reference pairs of multi-represented pinned classes, and all remaining indices.

\emph{Type~III relations.}
First consider an index absent from Type~III equations.
By \eqref{eq:omin}, $o_i\ge1$ for a Type~I index and $o_i\ge2$ otherwise.
If $r_i\ge s-1$, then $x_i\ge \widehat\theta_i$; otherwise $x_i=o_i+r_i$.
Thus a positive deficit requires $r_i<s-1$ and is at most $s-1$.
A zero relation column permits the unit assignment and has no positive deficit.

For an index appearing in Type~III equations, the deficit is at most $sq_i$.
A Type~I demand is at most $s$. For other indices, $q_i=1$ still gives $o_i\ge1$, while $q_i\ge2$ gives demand at most $s+1\le sq_i$.
Since $\sum_iq_i=3\dIII$, this group loses at most
\[
s\sum_iq_i=3s\dIII.
\]

\emph{Reference-pair repetitions.}
For $H\in\Pclasses$ with $|H\cap\Ecoords|\ge2$, each reference-pair index satisfies $r_i\ge|H\setminus\Ecoords|$.
The remaining positive deficits at these indices total at most
\[
2\sum_{\substack{H\in\Pclasses\\|H\cap\Ecoords|\ge2}}\bigl(s-1-\min(|H\setminus\Ecoords|,s-1)\bigr).
\]
An index in several reference pairs needs to be covered only once; this sum merely relaxes the upper bound.

\emph{The remaining relation rows.}
It remains to bound the deficits at indices outside $\mathcal T$, the Type~III supports, and the reference pairs just treated. Each of the $\dII$ repeated-representation relations contains at most four such indices. After the selected Type~I indices and the reference-pair indices are removed from \eqref{eq:shared-row}, each of the $\dC$ nonreference relations contains at most two.
This restricts the columns being counted; it does not set removed auxiliary values to zero.

For these remaining indices, $\widehat\theta_i=\theta_i$. Equal columns in the full $R$ permit a pair assignment and imply
\[
x_i+x_j\ge \widehat\theta_i+\widehat\theta_j-s-1.
\]
A positive-deficit index has $\widehat\theta_i>1$, since $o_i\ge1$.
Thus $\widehat\theta_i=s+1-\sigma_i$. Positive deficits also give $r_i,r_j<s-1$, so $x_i=o_i+r_i$ and $x_j=o_j+r_j$.
Substitute these identities into \eqref{eq:pairdemand}.

For $h$ positive-deficit indices having the same nonzero column, their total deficit is at most
\[
\begin{cases}
s-1,&h=1,\\
(s+1)h/2,&h\ge2.
\end{cases}
\]
The second line follows by summing the inequalities that each pair of deficits totals at most $s+1$.
We next convert these column-group bounds into row-support bounds.

Let relation row $j$ have support bound $\lambda_j\in\{2,4\}$, and let $h_j$ count positive-deficit columns of $R$ equal to the unit vector $\vv e_j$.
A nonunit column has at least two nonzero entries, and its column-group deficit is at most $s-1$ times the number of indices.
Charge this part at rate $(s-1)/2$ per nonzero entry.

Beyond the same baseline charge, a unit-column group contributes respectively
\[
0\ (h_j=0),\qquad (s-1)/2\ (h_j=1),\qquad h_j\ (h_j\ge2).
\]
For $s\ge5$ and $\lambda_j\ge2$, each expression is at most $(s-3)\lambda_j/2$.
The total deficit is consequently at most
\[
\frac{s-1}{2}\sum_j\lambda_j+\frac{s-3}{2}\sum_j\lambda_j
=(s-2)\sum_j\lambda_j.
\]
Therefore a relation supported on at most $\lambda_j$ of these indices causes a loss at most $(s-2)\lambda_j$. Applied to the two relevant relation types, the losses are
\[
\begin{array}{c|c|c}
\text{source}&\lambda_j&\text{lost demand}\\\hline
\text{repeated Type~II representation}&4&4(s-2)\\
\text{nonreference class consistency}&2&2(s-2).
\end{array}
\]

On the other hand, truncated repetition satisfies
\[
\sum_{i\notin\mathcal T}\min(r_i,s-1)
\le2\sum_{H\in\Pclasses}\min(|H\setminus\Ecoords|,s-1).
\]
For a pinned class with $|H\cap\Ecoords|\ge2$, combine this repetition with the deficit at its reference-pair indices. Their total is at most $2(s-1)$. There are at most $\dC$ such classes, so this part contributes at most $2(s-1)\dC$.

\emph{Summation.}
We now add the demand. Equation~\eqref{eq:free-total} contributes at least
\[
n_{\mathrm F}+(T_s-s-1)m
\]
from the free classes. Equations~\eqref{eq:F6} and \eqref{eq:pinned-selected-count} contribute at least
\[
n+d-t-n_{\mathrm F}+(s-3)\eta
\]
from the pinned-class Type~I indices, after reference repetition has been charged. Finally, the $t$ indices in $\Lset^c$ demand $(s+1)t$. Their sum is exactly the right side of \eqref{eq:shared-count}.

The Type~II equations supply $2(n+t-\dIII)$ occurrences. The three losses proved above are
\[
3s\dIII,\qquad 4(s-2)\dII,\qquad
\bigl(2(s-2)+2(s-1)\bigr)\dC.
\]
Adding supply and losses gives the left side of \eqref{eq:shared-count}. Every deficit is assigned to one of the three groups above, so none is counted twice.

\subsubsection{The Resulting Occurrence Inequality}

\begin{proposition}\label{prop:occurrence}
If $s\ge5$ and $\dI=0$, then
\begin{align}
&(T_s-s-1)c-(2T_s-2s-3)n\notag\\
&\quad\ge(T_s-4s+2)\dIII+(T_s-5s+8)\dII\notag\\
&\qquad+(T_s-5s+6)\dC+(s-2)t+(s-3)\eta.
\label{eq:shared-C-general}
\end{align}
\end{proposition}
\begin{proof}
Since $\dI=0$, equations~\eqref{eq:C} and \eqref{eq:sources} give
\[
m=2n-c+d,\qquad d=\dIII+\dII+\dC.
\]
Substitute these identities into \eqref{eq:shared-count} and move $(T_s-s-1)c$ to the left. The coefficient of $n$ becomes $2T_s-2s-3$. For a relation source with loss coefficient $L$, the coefficient on the right is $T_s-s-L$. Hence the three coefficients are
\[
\begin{aligned}
(T_s-s)-(3s-2)&=T_s-4s+2,\\
(T_s-s)-(4s-8)&=T_s-5s+8,\\
(T_s-s)-(4s-6)&=T_s-5s+6.
\end{aligned}
\]
The remaining coefficients are $s-2$ for $t$ and $s-3$ for $\eta$, proving \eqref{eq:shared-C-general}.
\end{proof}

For $s=5$, substitute $T_5=21$ to obtain
\begin{equation}
\boxed{3\dIII+4\dII+2\dC+3t+2\eta\le n-15(2n-c).}
\label{eq:AP}
\end{equation}
This five-block inequality requires $\dI=0$, but places no vanishing assumption on $\dII,\dC$, or $\dIII$.
To justify dropping the structural terms, note that
\[
T_s-5s+6\ge\frac{3(s+1)^2}{4}-6(s+1)+11\ge2\qquad(s\ge5).
\]
The other source coefficients exceed this one by two and $s-4$, and the coefficients of $t,\eta$ are nonnegative. Hence
\begin{equation}
\boxed{(T_s-s-1)c\ge(2T_s-2s-3)n,\qquad s\ge5,\ \dI=0.}
\label{eq:shared-c-simple}
\end{equation}
This gives an additional restriction when $\dI=0$; the weighted theorem remains applicable to arbitrary relation sources.

\subsection{Classwise Refinement of the Weighted Bound}

The universal assignment family used for \eqref{eq:weighted-effective} treats all coordinate classes in the same way. It already forces the fourfold aggregate requirement
\[
2(s+2)t+8n_{\mathrm F}.
\]
A particular coordinate class may force a larger requirement.  The following analysis first obtains a guaranteed correction for each individual class.  It then adds the corrections for the actual class partition and finally minimizes over all class partitions compatible with the global counts.  This order separates the proof for one class from the later finite minimization.

There are three optimization operations, used in this order:
\begin{enumerate}
\item for one fixed class, take the maximum over its valid assignment families;
\item for one fixed class partition, add the gains of its classes;
\item because the actual partition is unknown, take the minimum over all admissible partitions.
\end{enumerate}
The first operation selects the strongest valid test for an actual class; the last makes the result valid for every possible class partition.

\subsubsection{Local Gain from a Free Class}
\label{subsec:classgain}

Define the parity gain
\begin{equation}
\gamma_s(l)=\begin{cases}
0,&l=0,\\
s/2,&l\text{ positive and odd},\\
(s-1)/2,&l\text{ positive and even}.
\end{cases}
\label{eq:eta}
\end{equation}
For a free class of size $l$ containing no unselected Type~I equation, define its fourfold guaranteed gain by
\begin{equation}
\begin{aligned}
\operatorname{gain}_{\mathrm F}(l)=\max\bigl\{&0,
4(s+1)(l-1)-4\floor{l^2/4}\\
&-2sl,\ 4\gamma_s(l)\bigr\}.
\label{eq:class-free-gain}
\end{aligned}
\end{equation}
The three entries correspond to retaining the universal family, using auxiliary-unit assignments, and using a parity-dependent family from the tree $K_H$. We now prove the two nonzero candidates. If a free class has an unselected Type~I row, we use gain zero.

Consider a free class of size $l$ with no unselected Type~I row.
The auxiliary-unit family improves on the original half-weight coordinate family by at least
\begin{equation}
(s+1)(l-1)-\floor{l^2/4}-\frac{s}{2}l.
\label{eq:Nunitgain}
\end{equation}
This replacement changes only coordinates in free classes, not the cumulative use of coordinates in pinned classes $\omega_u$ entering relation processing.
Thus \eqref{eq:delta-effective}--\eqref{eq:rho-effective} remain valid.

Choose the anchor coordinate $c_H$ from Corollary~\ref{cor:free-anchor}; each minimum-support solution is zero there.
Sums, merging, and deletion preserve this property. When the auxiliary part is zero, all coordinates in this class agree, and the zero reference value forces all of them to be zero.
A nonzero full assignment therefore has either a nonzero auxiliary part or a nonzero coordinate in another free class retaining half-weight units. Its assigned weight remains at most one.

For the parity-dependent candidate $\gamma_s(l)$, use the selected-equation tree $K_H$ defined in Section~\ref{sec:demands}.

If $l$ is odd, choose the larger bipartition class and place a weight-one coordinate unit at each of its vertices.
The bipartition assigns the endpoints of every Type~I edge to opposite parts.
Acyclicity allows this assignment to be made successively; each edge is used by at most one chosen coordinate.
Relative to the $l$ half-weight units, the gain is at least $s/2$.

For even $l$, let $a$ be the largest independent-vertex-set size and $\nu$ the largest matching size. The tree $K_H$ is bipartite. By K\H{o}nig's theorem, $\nu$ equals the minimum vertex-cover size; the complement of a minimum vertex cover is a maximum independent set. Hence $a+\nu=l$.
Without a matching covering all coordinates, $\nu<l/2$, so $a\ge l/2+1$.
The corresponding weight-one coordinate units gain at least $s$.

It remains to consider a matching covering all coordinates.
Contract the matching edges. The resulting graph is a tree and therefore has a vertex of degree at most one. Let $uv$ be the corresponding matching edge; at most one edge joins $\{u,v\}$ to the other coordinates.
If such an edge exists, write it as $vr$.
Among the remaining coordinates choose $l/2-1$ mutually nonadjacent vertices, excluding $r$: each remaining connected part has balanced bipartition classes, so choose the side avoiding $r$.
Use three half-weight assignments supported on $\{u\},\{v\},\{u,v\}$ and weight-one units at those remaining chosen coordinates.

The cumulative use of $uv$ is one, that of $vr$ is at most one, and every other edge also satisfies the auxiliary-use bound.
The total assignment weight is $(l+1)/2$ and the weighted coordinate sum is $(l+2)/2$.
Hence the initial requirement is
\[
\frac{(s+1)(l+1)-(l+2)}2
=\frac{s}{2}l+\frac{s-1}{2},
\]
which proves the even case of \eqref{eq:eta}.
In this matching construction, each coordinate's weighted one-count is also at most one.
Together with the choices on other classes, this keeps zero-auxiliary nonzero-coordinate assignments within the individual-weight bound needed for fractional pairing. Multiplying the two improvements in $\Phi$ by four proves \eqref{eq:class-free-gain}.

\subsubsection{Local Gain from a Pinned Class}

\begin{lemma}[Pinned-class gain]
\label{lem:pinned-class-gain}
Consider a pinned class $H$.
Let $d_{\mathrm{II},H}$ count additional Type~II representations at coordinates already represented, and put
\[
a=|H\setminus\Ecoords|,\qquad
\rho=|H\cap\Ecoords|-1.
\]
Let $\varepsilon=1$ exactly when $H$ contains an unselected Type~I equation, and let $\varepsilon=0$ otherwise.
Thus $a$ is the number of unrepresented coordinates and $\rho+1$ is the number of represented coordinates. For $a\ge1$, set
\[
\tau=8a-4s+4+(3s+1)\rho
\]
and define the fourfold gain, after reserving $4d_{\mathrm{II},H}$ separately, by
\begin{align}
\operatorname{gain}_{\mathrm P}(a,0,0)
&=\max\{0,2a(s+1-a),\notag\\
&\hspace{4em}4\gamma_s(a)\}+[\tau]_+,\notag\\
\operatorname{gain}_{\mathrm P}(a,\rho,0)&=[\tau+4\gamma_s(a)]_+ &&(\rho\ge1),\notag\\
\operatorname{gain}_{\mathrm P}(a,0,1)
&=4\gamma_s(a)\mathbf1_{\{a\le2\}}+[\tau]_+,\notag\\
\operatorname{gain}_{\mathrm P}(a,\rho,1)
&=[\tau+4\gamma_s(a)\mathbf1_{\{a\le2\}}]_+
&&(\rho\ge1).
\label{eqfull:pinned-price}
\end{align}
The choice $\varepsilon=1$ is possible only if $a+\rho\ge2$. For $a=0$, we use the convention $\varepsilon=0$ and the guaranteed gain is $(s+3)\rho$. In every case the additional representations at the same coordinates contribute a further $4d_{\mathrm{II},H}$ on the fourfold scale.
\end{lemma}

\begin{proof}
There are no parallel Type~I equations on one coordinate pair. Indeed, adding two such equations would give $z_i+z_j=0$ for two distinct auxiliary forms, contradicting the nonrepetition property of a shortest sequence stated in Section~\ref{sec:baseline}. Since $|H|=a+\rho+1$, a class with $a+\rho=1$ has only two coordinates; its selected Type~I equation already uses their unique pair, so it cannot contain an unselected Type~I equation. This proves $\varepsilon=1\Rightarrow a+\rho\ge2$ and also shows that the graph induced by one or two unrepresented coordinates is acyclic.

The cases in \eqref{eqfull:pinned-price} use the following constructions. The original weighted family, corresponding to gain zero, remains available in every row.
\begin{center}
\footnotesize
\setlength{\tabcolsep}{2pt}
\begin{tabular}{@{}ccc>{\raggedright\arraybackslash}p{0.44\columnwidth}@{}}
\toprule
$a$ & \shortstack{Represented\\coordinates} & \shortstack{Unselected\\Type~I} & Additional construction\\
\midrule
$0$ & $\rho+1$ & not used & fully represented-class calculation\\
$\ge1$ & $1$ & no & units, matching, and pair forcing\\
$\ge1$ & $\ge2$ & no & matching and pair forcing\\
$\ge1$ & $1$ & yes & pair forcing; matching if $a\le2$\\
$\ge1$ & $\ge2$ & yes & pair forcing; matching if $a\le2$\\
\bottomrule
\end{tabular}
\end{center}
For $a=0$, ``not used'' means that writing $\varepsilon=0$ is only a convention; it does not assert that the class has no unselected Type~I equation. Here ``pair forcing'' means imposing that every fixed Type~II pair of $H$ is zero, and ``matching'' refers to the parity/matching assignment used in the proof of \eqref{eq:class-free-gain}. The first construction below gives \eqref{eq:one-reference-gain} when there is one represented coordinate. The second gives \eqref{eq:Gzero} by pair forcing. The third proves \eqref{eq:pureGprice} for a fully represented class.

When the class has exactly one represented coordinate and contains no unselected Type~I equation, $a=|H|-1$. Its $a$ auxiliary-unit assignments, with the reference coordinate zero, have total coordinate weight at most $a(a+1)/2$. Ordering the supports by containment as in \eqref{eq:pinned-demand} bounds the $j$th weight by $j$, giving this sum. Their initial $\Phi$ is at least $(s+1)a-a(a+1)/2$, improving the half-weight coordinate family by $a(s+1-a)/2$.
There is no nonreference Type~II relation in this class, so the increased coordinate one-counts do not change any nonreference-relation loss. Each auxiliary index is still used with total weight at most one.

We may additionally force the reference pair to zero. Its one-count is at most two, so the loss is at most $s+1$; removing its contribution at all $a+1$ positions saves $2(a+1)$. This adds $[2a-s+1]_+$ to the preceding initial improvement. Additional Type~II representations at the same reference can then be forced to zero at cost at most $s+1$ each, in place of the original effective cost $2s+1$.
Thus, in fourfold units, such a class contributes at least
\begin{equation}
\begin{aligned}
&\max\{0,2a(s+1-a),4\gamma_s(a)\}\\
&\qquad+4[2a-s+1]_++4d_{\mathrm{II},H}.
\end{aligned}
\label{eq:one-reference-gain}
\end{equation}
The last term is valid also when $2(a+1)<s+1$: for $d_{\mathrm{II},H}\ge1$, forcing the pairs saves at least $d_{\mathrm{II},H}$ in $\Phi$, since $2(a+1)\ge4$ and $s\ge5$.
The auxiliary-unit option requires the class to contain no unselected Type~I equation. If the class does contain one, the matching option remains available when the subgraph on its unrepresented coordinates is acyclic. An induced graph on one or two such coordinates is always acyclic.

One choice is to omit the initial units at nonreference Type~II coordinates, retain the other $a$ half-weight units, and successively force all $\rho+1+d_{\mathrm{II},H}$ Type~II pairs of this class to zero.
Each pair has one-count at most two, so Lemma~\ref{lem:fractional} enforces its vanishing at cost at most $s+1$.
All represented-coordinate offsets are already zero; hence every additional and nonreference relation in this class now holds.

Its $a+\rho+1$ fixed pairs also vanish, so their full contribution bound $2(a+\rho+1)$ can be removed from the comparison.
Subtract the omitted-assignment and pair-processing costs, then restore the original relation costs no longer needed. The net gain is
\begin{align}
&-\frac{s+1}{2}\rho
-(s+1)(\rho+1+d_{\mathrm{II},H})\notag\\
&\quad+2(a+\rho+1)
+(2s+1)d_{\mathrm{II},H}\notag\\
&\quad+\frac{9s-1}{4}\rho\notag\\
&=2a+1-s
+\frac{3s+1}{4}\rho+sd_{\mathrm{II},H}.
\label{eq:Gzero}
\end{align}
If it is negative, keep the original family and gain zero.
If the Type~I rows between the $a$ unrepresented coordinates are acyclic, the matching construction adds $\gamma_s(a)$ to \eqref{eq:Gzero}. It changes only those coordinates, leaving the others zero.

A class in which every coordinate has a Type~II representation permits a finer joint treatment.
Its gain is at least
\begin{equation}
\frac{s+3}{4}d_{\mathrm C,H}+d_{\mathrm{II},H}.
\label{eq:pureGprice}
\end{equation}
Only $d_{\mathrm C,H}=1,d_{\mathrm{II},H}=0$, consisting of two coordinates and one Type~I index, needs a separate calculation.
Increase the nonreference coordinate unit's weight from $1/2$ to one, gaining $(s+1)/2$ initially.
For $\psi_u+\psi_{u_H}+\omega_u=0$, let the two violating groups have weights $x,y$, with $x\le3,y\le2$.
If the two coordinate one-counts before processing are $w_u,w_{u_H}$, their unused contribution satisfies
\[
4-w_u-w_{u_H}\ge(x-y-1)_+.
\]
Indeed, the satisfying assignments obey $\psi_u\le\psi_{u_H}+\omega_u$ and cumulative $\omega_u$ is at most one, giving $w_u\le y+3-x$ and $w_{u_H}\le2$.

Combining unused contribution with the current decreases bounds the effective cost by
\[
\begin{aligned}
&(s+1)\min\{x,\max(1,x/2)\}
+(s+1)\min\{y,\max(1,y/2)\}\\
&\qquad-y-(x-2)_+-(x-y-1)_+
\le\frac{5s-1}{2}.
\end{aligned}
\]
For fixed $x$, a maximum is attained at $y=1$. Comparing $x\in[0,2]$ and $x\in[2,3]$ gives the stated bound.
Thus the gain relative to the original initial requirement and nonreference cost is
\[
\frac{s+1}{2}+\frac{9s-1}{4}-\frac{5s-1}{2}
=\frac{s+3}{4}.
\]
For $d_{\mathrm C,H}\ge2,d_{\mathrm{II},H}=0$ or $d_{\mathrm{II},H}\ge1$, \eqref{eq:Gzero} is at least \eqref{eq:pureGprice}; for $d_{\mathrm C,H}=0,d_{\mathrm{II},H}\ge1$, it is at least $d_{\mathrm{II},H}$.

It remains to justify that the term $4d_{\mathrm{II},H}$ may be retained separately from the positive-part gain. Put
\[
x=2a+1-s+\frac{3s+1}{4}\rho=\frac{\tau}{4},
\qquad q=d_{\mathrm{II},H}.
\]
Since $a\ge1$, we have $x\ge1-s$. More generally, for $y\ge1-s$ and $q\ge0$,
\begin{equation}
[y+sq]_+\ge[y]_++q.
\label{eq:positive-separation}
\end{equation}
For $y\ge0$ this follows from $sq\ge q$. For $y<0$, it is immediate when $q=0$, while for $q\ge1$,
\[
y+sq\ge1-s+sq=q+(s-1)(q-1)\ge q.
\]
Applying \eqref{eq:positive-separation} to $y=x$ or to $x$ plus the applicable matching gain proves the separated $q$ term in every row where the gain is inside a positive part. In the two $\rho=0$ rows, the matching term lies outside that positive part. For $q=0$, choose the better of the original and matching constructions. For $q\ge1$, the combined matching-and-pair-forcing construction satisfies
\[
x+(s-1)q\ge2a\ge2,
\]
so the matching term, $[x]_+$, and the additional $q$ are retained simultaneously. Multiplying by four proves the separate contribution $4d_{\mathrm{II},H}$ and completes \eqref{eqfull:pinned-price}.
\end{proof}

\subsubsection{Compatibility of the Classwise Choices}

Process each two-coordinate case first, then the other relations. Different classes use disjoint coordinate sets, so their gains can be added.

The fractional-processing hypotheses continue to hold for three reasons.
\begin{enumerate}
\item Every auxiliary one-count remains at most one.
\item In a class replaced by auxiliary units, the chosen anchor or reference coordinate is zero, so zero auxiliary values force every coordinate offset in that class to zero. In every other free class, coordinate one-counts are at most one. Thus a nonzero assignment with zero auxiliary values still has a nonzero free-class coordinate whose one-count bounds its weight by one.
\item For every nonreference Type~II relation processed by the ordinary loss bound, its represented coordinate still has one-count at most one half. The exceptional classes are processed either by forcing every pair to zero or by the separate two-coordinate calculation.
\end{enumerate}
Therefore the local gains may be added without changing any loss estimate used above.

\subsubsection{The Guaranteed Correction over All Coordinate Classes}
\label{subsec:gain-recursion}

Let $\Pi$ denote one allocation of the coordinate classes.  For a free class $H$, put $l_H=|H|$, and let $\varepsilon_H=1$ if the class contains an unselected Type~I equation and $0$ otherwise.  For a pinned class $H$, put
\[
a_H=|H\setminus\Ecoords|,\qquad \rho_H=|H\cap\Ecoords|-1,
\]
and use the same flag $\varepsilon_H$ when $a_H>0$.  For $a_H=0$, use the convention
\[
\operatorname{gain}_{\mathrm P}(0,\rho_H,0)=(s+3)\rho_H.
\]
The correction certified by the preceding local constructions is
\begin{equation}
\begin{aligned}
\Gamma(\Pi)=4\dII
&+\sum_{H\in\Fclasses}(1-\varepsilon_H)
  \operatorname{gain}_{\mathrm F}(l_H)\\
&+\sum_{H\in\Pclasses}
  \operatorname{gain}_{\mathrm P}(a_H,\rho_H,\varepsilon_H).
\end{aligned}
\label{eq:actual-class-gain}
\end{equation}
The separate term $4\dII$ is justified by \eqref{eq:Gzero}: after the positive-part gain has been reserved, every additional Type~II representation still contributes at least one unit to $\Phi$, or four units on the present scale.

For the global count tuple
\[
\vv{\kappa}=(\dI,\dII,\dC,\dIII,t,n_{\mathrm F}),
\qquad d=\dI+\dII+\dC+\dIII,
\]
put
\[
m=2n-c+d,\qquad
N_{\mathrm{P},0}=2n-n_{\mathrm F}-|\Ecoords|.
\]
Let $\mathfrak P(\vv{\kappa})$ contain all class allocations satisfying
\begin{equation}
\begin{gathered}
\sum_{H\in\Fclasses}l_H=n_{\mathrm F},\qquad
|\Fclasses|=m,\qquad l_H\ge s+1,\\
\sum_{H\in\Pclasses}a_H=N_{\mathrm{P},0},\qquad
\sum_{H\in\Pclasses}\rho_H=\dC,\\
\sum_{H\in\Fclasses\cup\Pclasses}\varepsilon_H\le\dI,\qquad
\varepsilon_H=1\Longrightarrow a_H+\rho_H\ge2
\quad(H\in\Pclasses).
\end{gathered}
\label{eq:admissible-class-allocations}
\end{equation}
The set $\mathfrak P(\vv{\kappa})$ is deliberately a relaxation: it need not fix the number of pinned classes and may contain allocations that do not arise from a representation.  Every actual class partition does belong to it, so enlarging the set can only weaken the resulting lower bound.

Define the guaranteed correction by
\begin{equation}
\boxed{
G_s(\vv{\kappa})=\min_{\Pi\in\mathfrak P(\vv{\kappa})}\Gamma(\Pi).
}
\label{eq:Gs-definition}
\end{equation}
Thus $\Gamma(\Pi)$ refers to one specified allocation, whereas $G_s(\vv{\kappa})$ is the smallest correction compatible with the global counts.  In particular, if $\Pi_{\mathrm{act}}$ is the actual coordinate-class partition, then
\[
G_s(\vv{\kappa})\le\Gamma(\Pi_{\mathrm{act}}).
\]

Applying the weighted comparison to $\Pi_{\mathrm{act}}$ first gives
\begin{equation}
\begin{aligned}
2(s+2)t+8n_{\mathrm F}+\Gamma(\Pi_{\mathrm{act}})
\le{}&2(8-s)n+(4s+6)\dIII\\
&+(6s+4)\dII+(7s-3)\dC.
\end{aligned}
\label{eq:weighted-with-actual-gain}
\end{equation}
Replacing $\Gamma(\Pi_{\mathrm{act}})$ by its lower bound $G_s(\vv{\kappa})$ yields the central necessary inequality
\begin{equation}
\boxed{
\begin{aligned}
2(s+2)t+8n_{\mathrm F}+G_s(\vv{\kappa})
\le{}&2(8-s)n+(4s+6)\dIII\\
&+(6s+4)\dII+(7s-3)\dC.
\end{aligned}}
\label{eq:weighted-with-gain}
\end{equation}
All terms are measured on the fourfold scale of the weighted residual requirement.  The first two terms on the left are forced by the uniform assignments, $G_s(\vv{\kappa})$ is the additional requirement guaranteed by the coordinate classes, and the right side is the largest contribution remaining after the three relation losses have been charged.  The count $\dI$ does not appear explicitly because the initial weighted family already satisfies every Type~I equation; it enters through the admissible allocations in \eqref{eq:Gs-definition}.

The definition \eqref{eq:Gs-definition} is the only form needed in the main proof.  Appendix~\ref{app:gain-evaluation} gives finite recurrences that evaluate this minimum exactly for the numerical bounds below.

\subsubsection{Resulting Counting Bounds}
\label{subsec:common-substitution}

We now record the output of the two refinements. The simplified inequalities give immediate length bounds, whereas the full inequality retains the coordinate-class counts used in Section~\ref{sec:class-results}.

Equation~\eqref{eq:weighted-c-simple} permits arbitrary $\dI$; \eqref{eq:shared-c-simple} applies only to $\dI=0$.
Before rounding, their coefficients for $\dI=0$ compare as follows:
\begin{center}
\begin{tabular}{cccc}
\toprule
$s$&Weighted&Occurrences&Stronger\\
\midrule
5&$15n/8$&$29n/15$&Occurrence\\
6&$27n/14$&$45n/23$&Occurrence\\
7&$63n/32$&$63n/32$&Equal\\
8&$2n$&$85n/43$&Weighted\\
\bottomrule
\end{tabular}
\end{center}
The occurrence bound is not stronger for every number of blocks. Structural correction terms in the full inequalities must still be retained independently.

For integer lengths the two branches satisfy
\begin{align}
\dI=0:\quad c&\ge\max\Biggl\{\ceil{\frac{9sn}{4(s+1)}},\notag\\
&\hspace{3em}\ceil{\left(2-\frac1{T_s-s-1}\right)n}\Biggr\},\label{eq:joint-c-zero}\\
\dI\ge1:\quad c&\ge\ceil{\frac{9sn}{4(s+1)}}+1.\label{eq:joint-c-positive}
\end{align}
A bound valid in every case is the smaller of the two branch bounds. Substituting $n=sk$ gives the following starting bounds, before the classwise correction is imposed:
\begin{center}
\begin{tabular}{ccc}
\toprule
$s$&$k=4$&$k=8$\\
\midrule
5&$c\ge39$&$c\ge76$\\
6&$c\ge47$&$c\ge94$\\
7&$c\ge56$&$c\ge111$\\
8&$c\ge64$&$c\ge128$\\
\bottomrule
\end{tabular}
\end{center}
For five eight-bit blocks, for example, the $\dI=0$ branch requires $c\ge78$, whereas $\dI\ge1$ gives $c\ge76$; the combined conclusion is $c\ge76$.
These are direct consequences of the two simplified inequalities. The case $s=4$ is not included.

Further strengthening must retain the full joint restriction on $n_{\mathrm F},t$, rather than only length inequalities obtained after dropping structural terms.
Before adding the classwise gain $G_s(\vv{\kappa})$, \eqref{eq:weighted-effective} gives
\begin{equation}
\begin{array}{c|l}
s&\text{Joint weighted count}\\\hline
5&14t+8n_{\mathrm F}\le6n+26\dIII+34\dII+32\dC\\
6&16t+8n_{\mathrm F}\le4n+30\dIII+40\dII+39\dC\\
7&18t+8n_{\mathrm F}\le2n+34\dIII+46\dII+46\dC\\
8&20t+8n_{\mathrm F}\le38\dIII+52\dII+53\dC
\end{array}
\label{eq:weighted-all-thresholds}
\end{equation}
These are instances of one argument.
The same assignment construction, relation processing, and coordinate-weight comparison give all four rows.  Replacing the uniform class estimate by $G_s(\vv{\kappa})$ gives \eqref{eq:weighted-with-gain}, the full class-sensitive form common to all four values of $s$.

\section{Class-Sensitive Lower Bounds}
\label{sec:class-results}

We now convert the class-sensitive comparison into explicit lower bounds.  For a candidate length $c$, every shortest representation determines an integer tuple $\vv{\kappa}$ in the finite domain below and must satisfy \eqref{eq:weighted-with-gain}.  We therefore minimize the difference between the two sides over that entire domain.  A positive minimum means that every allowed tuple violates the necessary inequality, so length $c$ is impossible.

\subsection{Finite Integer Domain}

Fix $s\ge5$, $k\ge1$, and a candidate length $c$, and put $n=sk$.  The four relation-source counts are nonnegative integers and satisfy
\[
d=\dI+\dII+\dC+\dIII,
\qquad
m=2n-c+d.
\]
The identities and bounds already proved give the complete range
\begin{equation}
\begin{aligned}
\max(0,c-2n)\le d\le\min\biggl\{&c-n,
c-2n+\floor{\frac{2n}{s+1}},\\
&\floor{\frac{(s+1)c-(2s+1)n}{s}}\biggr\}.
\end{aligned}
\label{eq:class-finite-d}
\end{equation}
Here the three upper bounds follow, respectively, from the number $c-n$ of auxiliary forms, from Lemma~\ref{lem:N}, and from \eqref{eq:excess} after its nonnegative coordinate excesses are dropped.

For each such choice, take every integer $t$ with
\begin{equation}
0\le t\le c-n.
\label{eq:class-finite-t}
\end{equation}
Since
\[
|\Ecoords|=n+t-\dIII-\dII,
\]
the number $n_{\mathrm F}$ of coordinates in free classes satisfies
\begin{equation}
\begin{gathered}
(s+1)m\le n_{\mathrm F}
\le\min\{2n-|\Ecoords|,\ c-n-t+m\},\\
m=0\Longrightarrow n_{\mathrm F}=0,
\qquad |\Ecoords|-\dC\ge0.
\end{gathered}
\label{eq:class-finite-N}
\end{equation}
The first lower bound uses the fact that each of the $m$ free classes contains at least $s+1$ coordinates.  The first upper bound uses the disjointness of the free classes and $\Ecoords$.  For the second, the free classes contain $n_{\mathrm F}-m$ selected Type~I equations, while at most $c-n-t$ such equations are available.  The final inequality is $|\Pclasses|=|\Ecoords|-\dC\ge0$.  Allowing equality only enlarges the integer domain and therefore cannot invalidate an exclusion.

Finally, set
\begin{equation}
N_{\mathrm{P},0}=2n-n_{\mathrm F}-|\Ecoords|.
\label{eq:class-pinned-zero}
\end{equation}
Let $\mathcal D_{s,k,c}$ be the set of all integer tuples $\vv{\kappa}$ satisfying the preceding conditions, and define
\begin{equation}
\begin{aligned}
\Delta_{s,k}(c):=
\min_{\vv{\kappa}\in\mathcal D_{s,k,c}}
\Bigl\{&2(s+2)t+8n_{\mathrm F}+G_s(\vv{\kappa})\\
&-2(8-s)n-(4s+6)\dIII\\
&-(6s+4)\dII-(7s-3)\dC\Bigr\}.
\end{aligned}
\label{eq:finite-excess}
\end{equation}
The convention is $\Delta_{s,k}(c)=+\infty$ when the domain is empty.

\begin{lemma}[Finite exclusion criterion]
\label{lem:finite-exclusion}
If $\Delta_{s,k}(c)>0$, then no shortest representation has length $c$.
\end{lemma}
\begin{proof}
Suppose a shortest representation had length $c$.  Its count tuple would belong to $\mathcal D_{s,k,c}$, and \eqref{eq:weighted-with-gain} would make the expression minimized in \eqref{eq:finite-excess} nonpositive.  Hence $\Delta_{s,k}(c)\le0$, a contradiction.
\end{proof}

\begin{lemma}[Monotonicity of the exclusion margin]
\label{lem:finite-monotonicity}
For fixed $s$ and $k$, the extended-real sequence $\Delta_{s,k}(c)$ is nonincreasing in the integer $c$:
\begin{equation}
\Delta_{s,k}(c+1)\le \Delta_{s,k}(c).
\label{eq:finite-monotonicity}
\end{equation}
\end{lemma}
\begin{proof}
If $\mathcal D_{s,k,c}$ is empty, the claim follows from the convention $\Delta_{s,k}(c)=+\infty$.  Otherwise, take any
\[
\vv{\kappa}=(\dI,\dII,\dC,\dIII,t,n_{\mathrm F})
\in\mathcal D_{s,k,c}
\]
and define
\[
\vv{\kappa}^{+}=(\dI+1,\dII,\dC,\dIII,t,n_{\mathrm F}).
\]
Then $d^{+}=d+1$, whereas
\[
m^{+}=2n-(c+1)+(d+1)=m.
\]

We first verify that $\vv{\kappa}^{+}\in\mathcal D_{s,k,c+1}$.  The lower bound for $d$ in \eqref{eq:class-finite-d} increases by at most one.  Each of the first two upper bounds increases by one, and the third satisfies
\[
\begin{aligned}
&\floor{\frac{(s+1)(c+1)-(2s+1)n}{s}}\\
&\qquad\ge
\floor{\frac{(s+1)c-(2s+1)n}{s}}+1.
\end{aligned}
\]
Thus $d+1$ remains in the permitted range.  The upper bound for $t$ in \eqref{eq:class-finite-t} also increases by one.  Moreover, $m$, $t$, $n_{\mathrm F}$, and
\[
|\Ecoords|=n+t-\dIII-\dII
\]
are unchanged.  Hence every condition in \eqref{eq:class-finite-N} remains valid; its only changing right-hand term, $c-n-t+m$, increases by one.  Consequently, $N_{\mathrm{P},0}$ is unchanged as well.

The only change relevant to \eqref{eq:admissible-class-allocations} is that the allowance for the flags $\varepsilon_H$ increases from $\dI$ to $\dI+1$.  Therefore
\[
\mathfrak P(\vv{\kappa})
\subseteq
\mathfrak P(\vv{\kappa}^{+}),
\qquad
G_s(\vv{\kappa}^{+})\le G_s(\vv{\kappa}).
\]
All other terms in the expression minimized in \eqref{eq:finite-excess} are identical for $\vv{\kappa}$ and $\vv{\kappa}^{+}$.  Taking the minimum over $\mathcal D_{s,k,c}$ proves \eqref{eq:finite-monotonicity}.
\end{proof}

Thus the candidate length $c$ is excluded whenever \eqref{eq:finite-excess} is positive.  By Lemma~\ref{lem:finite-monotonicity}, positivity at the largest candidate in an interval implies positivity throughout that interval.  It is therefore enough to evaluate the endpoint of each interval.  Appendix~\ref{app:gain-evaluation} gives the exact finite recurrence used below.

\subsection{Bounds Obtained from the Class-Sensitive Inequality}

\begin{proposition}[Class-sensitive lower bounds]
\label{prop:class-sensitive-bounds}
In the unrestricted binary-addition model,
\begin{equation}
\begin{array}{c|cc}
 & k=4 & k=8\\ \hline
s=5 & f_\oplus(5,4)\ge41 & f_\oplus(5,8)\ge82\\
s=6 & f_\oplus(6,4)\ge51 & f_\oplus(6,8)\ge101\\
s=7 & f_\oplus(7,4)\ge60 & f_\oplus(7,8)\ge119\\
s=8 & f_\oplus(8,4)\ge69 & f_\oplus(8,8)\ge138.
\end{array}
\label{eq:class-sensitive-results}
\end{equation}
\end{proposition}

\begin{proof}
The simplified bounds \eqref{eq:joint-c-zero}--\eqref{eq:joint-c-positive} give the starting value in the second column of Table~\ref{tab:class-finite}.  The fourth column gives a positive value of $\Delta_{s,k}(c)$ at the largest candidate $c_{\max}$ in the third column.  Lemma~\ref{lem:finite-monotonicity} gives
\[
\Delta_{s,k}(c)\ge\Delta_{s,k}(c_{\max})>0
\qquad(c\le c_{\max}),
\]
so Lemma~\ref{lem:finite-exclusion} excludes the entire candidate interval.  Appendix~\ref{app:gain-evaluation} gives the recurrence used to evaluate each endpoint.  The final column is the first length not excluded by the present necessary conditions.

\begin{table}[!ht]
\caption{Finite evaluation of the class-sensitive inequality.}
\label{tab:class-finite}
\centering\small
\setlength{\tabcolsep}{4pt}
\begin{tabular}{ccccc}
\toprule
$(s,k)$&\shortstack{Starting\\value}&\shortstack{Additionally\\excluded $c$}&\shortstack{Endpoint value\\$\Delta_{s,k}(c_{\max})$}&\shortstack{First value\\retained}\\
\midrule
$(5,4)$&39&39--40&16&41\\
$(5,8)$&76&76--81&4&82\\
$(6,4)$&47&47--50&4&51\\
$(6,8)$&94&94--100&4&101\\
$(7,4)$&56&56--59&20&60\\
$(7,8)$&111&111--118&36&119\\
$(8,4)$&64&64--68&40&69\\
$(8,8)$&128&128--137&36&138\\
\bottomrule
\end{tabular}
\end{table}

The preceding closed-form bounds exclude every smaller length, so every length below the last column is impossible.  This proves \eqref{eq:class-sensitive-results}.  The values of $\Delta_{s,k}(c)$ are in the fourfold scale of \eqref{eq:weighted-with-gain}.  The first retained value is only the limit of the present necessary conditions; the argument does not assert the existence of a representation of that length.
\end{proof}

Together with the four-block bound in Theorem~\ref{thm:B5}, Proposition~\ref{prop:class-sensitive-bounds} gives all lower bounds reported in Table~\ref{tab:comparison}.

\section{Constructive Upper Bounds}
\label{sec:upper}

We investigated constructive upper bounds for all ten parameter pairs in Table~\ref{tab:comparison}. Starting from known block-MDS representations, we applied block-basis changes, transposition, algebraic rewriting, block-border extension, and polynomial lifting. These methods improve four prior bounds: $103$ to $102$ for $(5,8)$, $210$ to $129$ for $(7,4)$, $212$ to $206$ for $(7,8)$, and $170$ to $166$ for $(8,4)$. For the remaining six pairs, Table~\ref{tab:comparison} retains the cited literature bounds. This makes no claim that any retained upper bound is optimal.

An explicit matrix--sequence pair proves an upper bound after three checks: every addition uses two forms already available, the selected outputs give the displayed matrix, and every nonempty square block submatrix of that matrix is nonsingular. Appendix~\ref{app:upper-instances} supplies the complete matrices and scalar sequences for the four reported pairs.

\subsection{MDS-Preserving Transformations and Sequence Rewriting}
\label{subsec:upper-preserving}

Let $M$ be block MDS and let $P_i,Q_i\in\operatorname{GL}(k,2)$. Both $M^T$ and
\begin{equation}
\operatorname{diag}(P_1,\ldots,P_s)M
\operatorname{diag}(Q_1,\ldots,Q_s)
\label{eq:upper-bases}
\end{equation}
are block MDS. Indeed, transposition preserves the rank of every square block submatrix, while the second operation multiplies each such submatrix on the left and right by invertible block-diagonal matrices. Hence input and output bases may be chosen separately.

Bases may also be assigned to intermediate vector forms. Suppose
$\vv w_j=A_j\vv w_a+B_j\vv w_b$, where
$A_j,B_j\in\F^{k\times k}$, and choose
$R_a,R_b,R_j\in\operatorname{GL}(k,2)$. With $\vv u_i=R_i\vv w_i$ for
$i\in\{a,b,j\}$, the same definition becomes
\begin{equation}
\begin{aligned}
\vv u_j={}&(R_jA_jR_a^{-1})\vv u_a\\
&+(R_jB_jR_b^{-1})\vv u_b.
\end{aligned}
\label{eq:upper-internal-bases}
\end{equation}
An internal basis and its inverse cancel in the represented map. At the scalar level, coordinate sums needed by several coefficient maps are computed once and reused; every addition used inside a nonidentity coefficient map remains part of the final count.

Transposing the coefficient propagation gives alternative expressions for the transposed map. We shorten the resulting sequence by replacing forms with equal two-summand expressions, identifying equal forms, and deleting unused definitions. Applied to the public $212$-addition seven-block eight-bit representation~\cite{lee2026,lee2026artifacts}, these operations give the $206$-addition representation in Appendix~\ref{app:upper-instances}, case~\ref{app:upper-7-8}.

\subsection{Two Construction Methods}

\subsubsection{Block-Border Extension}
\label{subsec:upper-border}

Let $M$ be an $s\times s$ block-MDS matrix and form
\begin{equation}
H=\begin{pmatrix}M&U\\V&D\end{pmatrix}.
\label{eq:upper-border}
\end{equation}
The block row and column containing $D$ are the new indices. Submatrices using neither new index are square block submatrices of $M$ and are already nonsingular. Let $I,J\subseteq\{1,\ldots,s\}$ satisfy $1\le|I|=|J|$. A submatrix using both new indices has the form
\[
\begin{pmatrix}M_{I,J}&U_I\\V_J&D\end{pmatrix},
\]
and block elimination gives
\begin{equation}
\begin{aligned}
&\begin{pmatrix}M_{I,J}&U_I\\V_J&D\end{pmatrix}
\text{ is nonsingular}\\
&\quad\Longleftrightarrow
D+V_JM_{I,J}^{-1}U_I\text{ is nonsingular}.
\end{aligned}
\label{eq:upper-schur}
\end{equation}
Together with $D$ and the square submatrices using exactly one new index, these are all new minors that must be checked. For the borders used below, the blocks represent elements of $\mathbb F_{2^4}$, so these checks reduce to nonvanishing determinants over that field.

The old representation can be reused efficiently. Put $P=M^{-1}U$ and let $\vv z$ be the new input block. Preparing
\begin{equation}
\vv x'=\vv x+P\vv z,
\qquad M\vv x'=M\vv x+U\vv z
\label{eq:upper-injection}
\end{equation}
injects the contribution of $\vv z$ into the old outputs. The new output $V\vv x+D\vv z$ may reuse the same prepared forms.

Starting from the six-block four-bit representation of length $90$, a chosen border, block bases, and rewriting give a seven-block representation of length
\[
90+39=129.
\]
Applying the construction again, now to the seven-block representation, gives an eight-block representation of length
\[
129+37=166.
\]
The two borders satisfy all the minor conditions above. The resulting matrices and scalar additions appear in Appendix~\ref{app:upper-instances}, cases~\ref{app:upper-7-4} and~\ref{app:upper-8-4}.

\subsubsection{Polynomial Lifting}
\label{subsec:upper-lift}

Duval and Leurent's criterion~\cite[Proposition 1 and Sections 6.1--6.3]{duval2018} evaluates a formal matrix over $\F[t,t^{-1}]$ at an invertible binary matrix $L$. The resulting block matrix is MDS when the minimal polynomial of $L$ is coprime to every nonzero formal square minor. Consequently, if all these minors are nonzero modulo an irreducible polynomial $p(t)$ with $p(0)=1$, the companion matrix of $p(t)^r$ may be substituted for $t$.

For the public five-block four-bit template~\cite{lee2026,lee2026artifacts}, the square minors are nonzero modulo
\[
p(t)=t^4+t+1.
\]
Take $r=2$ and let $L$ be the companion matrix of
\[
p(t)^2=t^8+t^2+1.
\]
Its minimal polynomial is $p(t)^2$, which is coprime to every formal minor because no such minor is divisible by $p(t)$. The substitution therefore gives a five-block eight-bit MDS matrix.

The template contains twelve eight-bit vector sums, contributing $12\cdot8=96$ binary additions. The four nonidentity coefficient maps consist of one occurrence of $L^{-3}$, one of $L$, and two of $L^{-1}$. Their respective binary costs are $3,1,1,1$, and hence
\begin{equation}
f_{\oplus}(5,8)\le12\cdot8+3+1+1+1=102.
\label{eq:upper-102}
\end{equation}
Appendix~\ref{app:upper-instances}, case~\ref{app:upper-5-8}, gives the resulting matrix, all $102$ additions, and the output coordinates.

\subsection{Verification and Resulting Upper Bounds}
\label{subsec:upper-verification}

\begin{proposition}\label{prop:upper-bounds}
The explicit representations in Appendix~\ref{app:upper-instances} give
\begin{equation}
\begin{aligned}
f_{\oplus}(5,8)&\le102,&
f_{\oplus}(7,4)&\le129,\\
f_{\oplus}(7,8)&\le206,&
f_{\oplus}(8,4)&\le166.
\end{aligned}
\label{eq:upper-summary}
\end{equation}
\end{proposition}
\begin{proof}
For each instance, Appendix~\ref{app:upper-instances} lists every addition in precedence order and identifies all $sk$ output forms. Substitution in these definitions yields the displayed binary matrix. Every nonempty square block submatrix of that matrix is nonsingular, so the matrix is block MDS. The four lists contain respectively $102,129,206$, and $166$ additions, proving~\eqref{eq:upper-summary}.
\end{proof}

The four counts in \eqref{eq:upper-summary} improve the prior values $103$, $210$, $212$, and $170$ for $(5,8)$, $(7,4)$, $(7,8)$, and $(8,4)$, respectively. For the other six pairs, Table~\ref{tab:comparison} retains the upper bounds and sources already available in the literature.

\section{Conclusion and Future Work}
\label{sec:conclusion}

We studied the minimum binary addition sequence length obtained by jointly choosing a block-MDS matrix and a sequence representing it. Expressing a shortest sequence as a linear system converts the MDS support condition into counting inequalities for coordinate classes and occurrences of auxiliary forms. The uniform attainable assignments first give closed-form bounds. Replacing their common estimate by the strongest valid estimate for each coordinate class produces the correction $G_s(\vv{\kappa})$ and the class-sensitive inequality~\eqref{eq:weighted-with-gain}. Its finite specializations give the lower bounds reported in Table~\ref{tab:comparison}.

We also improved four constructive upper bounds: the new counts are $102$, $129$, $206$, and $166$ for $(5,8)$, $(7,4)$, $(7,8)$, and $(8,4)$, respectively. Table~\ref{tab:comparison} gives the comparison, and Appendix~\ref{app:upper-instances} gives the matrices and complete scalar addition sequences.

The main open problem is to narrow the remaining intervals in Table~\ref{tab:comparison}. Sharper estimates for the attainable auxiliary assignments, the classwise correction $G_s(\vv{\kappa})$, or the equality cases of~\eqref{eq:weighted-with-gain} may strengthen the lower bounds while preserving the present algebraic and counting framework. The same information may also guide shorter constructions.

\appendices
\section{Exact Evaluation of the Class Correction}
\label{app:gain-evaluation}

This appendix gives an exact finite evaluation of the minimum in \eqref{eq:Gs-definition}.  The recurrence notation is confined to this appendix because it is a method for computing $G_s(\vv{\kappa})$, rather than an additional object in the lower-bound argument.

Let $b\ge0$ be the number of unselected-Type-I flags still available.  Define $\mathcal U_{\mathrm F}(N,M,b)$ as the minimum fourfold gain over $M$ free classes containing $N$ coordinates in total.  Its boundary values are
\[
\mathcal U_{\mathrm F}(0,0,b)=0,
\]
and $\mathcal U_{\mathrm F}(N,M,b)=+\infty$ if any argument is negative, if $M=0<N$, or if $N<(s+1)M$.  For $M>0$, minimize over integers satisfying
\[
s+1\le l\le N-(s+1)(M-1),\qquad
\varepsilon\in\{0,1\},\quad\varepsilon\le b.
\]
Then
\begin{equation}
\begin{aligned}
\mathcal U_{\mathrm F}(N,M,b)
=\min_{l,\varepsilon}
\bigl\{&(1-\varepsilon)\operatorname{gain}_{\mathrm F}(l)\\
&+\mathcal U_{\mathrm F}(N-l,M-1,b-\varepsilon)\bigr\}.
\end{aligned}
\label{eqfull:u}
\end{equation}
The recurrence chooses the size $l$ and the unselected-Type-I flag $\varepsilon$ of one free class and then removes that class.

Define $\mathcal U_{\mathrm P}(N,R,b)$ as the minimum fourfold gain over the relaxed pinned-class allocations with $N$ unrepresented coordinates and $R$ excess represented coordinates.  Set
\[
\mathcal U_{\mathrm P}(0,R,b)=(s+3)R
\qquad(R,b\ge0),
\]
and set the value to $+\infty$ if any argument is negative.  For $N>0$, minimize over integers satisfying
\[
1\le a\le N,\quad 0\le\rho\le R,\quad
\varepsilon\in\{0,1\},\quad\varepsilon\le b,
\]
and $\varepsilon=1\Rightarrow a+\rho\ge2$.  Then
\begin{equation}
\begin{aligned}
\mathcal U_{\mathrm P}(N,R,b)
=\min_{a,\rho,\varepsilon}
\bigl\{&\operatorname{gain}_{\mathrm P}(a,\rho,\varepsilon)\\
&+\mathcal U_{\mathrm P}(N-a,R-\rho,b-\varepsilon)\bigr\}.
\end{aligned}
\label{eqfull:v}
\end{equation}
Here $(a,\rho,\varepsilon)$ describes one pinned class.  The terminal value treats the remaining coordinates as fully represented pinned classes.  Unused unselected-Type-I flags are allowed in both recurrences.

Partitioning the unselected-Type-I allowance between the free and pinned classes gives
\begin{equation}
\boxed{
\begin{aligned}
G_s(\vv{\kappa})=4\dII+\min_{0\le b\le\dI}\bigl\{
&\mathcal U_{\mathrm F}(n_{\mathrm F},m,b)\\
&+\mathcal U_{\mathrm P}(N_{\mathrm{P},0},\dC,\dI-b)\bigr\}.
\end{aligned}
}
\label{eqfull:total-gain}
\end{equation}
Choosing the first class and then recursing gives every allocation in $\mathfrak P(\vv{\kappa})$, and every recursive choice satisfies the conservation conditions in \eqref{eq:admissible-class-allocations}. Hence the recurrence evaluates exactly the minimum over the already relaxed set $\mathfrak P(\vv{\kappa})$; the recurrence itself introduces no additional relaxation.

For each endpoint $c_{\max}$ in Table~\ref{tab:class-finite}, we enumerate the integer tuples in $\mathcal D_{s,k,c_{\max}}$, evaluate \eqref{eqfull:total-gain}, and take the minimum in \eqref{eq:finite-excess}.  All quantities are evaluated exactly.  The resulting endpoint values are reported in Table~\ref{tab:class-finite}.  Lemma~\ref{lem:finite-monotonicity} then applies the endpoint value to every preceding candidate in the same interval, so no separate evaluation of those candidates is needed.

For example, at $(s,k,c)=(5,8,81)$, the minimum is attained in the relaxed domain at
\[
(\dI,\dII,\dC,\dIII,t,m,n_{\mathrm F})
=(0,0,1,0,0,0,0).
\]
The two sides of \eqref{eq:weighted-with-gain} are then $276$ and $272$, so
\[
\Delta_{5,8}(81)=276-272=4>0.
\]
Lemma~\ref{lem:finite-exclusion} therefore excludes length $81$.  Lemma~\ref{lem:finite-monotonicity} excludes every preceding candidate in the interval $76\le c\le81$, while the closed-form starting bound excludes every smaller length.

\section{Explicit Matrices and Complete Addition Sequences}
\label{app:upper-instances}

This appendix gives the complete data for the four upper bounds proved in Section~\ref{sec:upper}.  Each case contains exactly $n=sk$ encoded matrix rows, $C$ additions in precedence order, and $n$ output indices.  All indices in this appendix start at zero.

\subsection*{Common Encoding}
Let $A\in\F^{n\times n}$.  For $0\le u<n$, encode row $u+1$ by the integer
\begin{equation}
r_u=\sum_{i=0}^{n-1}A_{u+1,i+1}2^i.
\label{eq:appendix-matrix-decoding}
\end{equation}
Thus bit $i$ of $r_u$ is the entry in column $i+1$.  Each displayed matrix item has the form $u:r_u$, where $r_u$ is written with the prefix \texttt{0x} and with leading zeros retained.  For $0\le p,q<s$, ordinary rows $pk,\ldots,(p+1)k-1$ and columns $qk,\ldots,(q+1)k-1$ form block $(p,q)$.

Number all available scalar forms by
\begin{equation}
v_i=x_{i+1}\quad(0\le i<n).
\label{eq:appendix-input-indexing}
\end{equation}
Each displayed sequence item $t:a+b$ means
\begin{equation}
v_t=v_a+v_b.
\label{eq:appendix-sequence-decoding}
\end{equation}
The targets are listed consecutively as $t=n,n+1,\ldots,n+C-1$, and every summand satisfies $a,b<t$.  Finally, an output item $u:q$ means
\begin{equation}
(A\vv x)_{u+1}=v_q.
\label{eq:appendix-output-decoding}
\end{equation}
Consequently, the three displayed lists determine both the complete binary matrix and a directly checkable length-$C$ addition sequence representing it.

\newlength{\WitnessCellWidth}
\newcount\WitnessEntriesPerRow
\newcount\WitnessEntryCount
\newenvironment{WitnessList}[2]{%
  \par\begingroup
  \ifCLASSOPTIONonecolumn
    \WitnessEntriesPerRow=#1\relax
  \else
    \WitnessEntriesPerRow=#2\relax
  \fi
  \WitnessEntryCount=0\relax
  \setlength{\WitnessCellWidth}{\dimexpr\linewidth/\WitnessEntriesPerRow\relax}%
  \parindent=0pt\footnotesize\ttfamily\noindent\ignorespaces
}{\par\endgroup}
\newcommand{\WitnessEntry}[1]{%
  \makebox[\WitnessCellWidth][l]{#1}%
  \advance\WitnessEntryCount by 1\relax
  \ifnum\WitnessEntryCount=\WitnessEntriesPerRow
    \par\WitnessEntryCount=0\relax
  \fi
  \ignorespaces}
\newcommand{\WitnessLabel}[1]{%
  \smallskip\noindent\textit{#1}\par\nobreak\vspace{1pt}}
\newcommand{\WitnessContinue}[3]{%
  \end{WitnessList}
  \WitnessLabel{#1}
  \begin{WitnessList}{#2}{#3}}
\newcommand{\WitnessContinueOneColumn}[3]{%
  \ifCLASSOPTIONonecolumn
    \WitnessContinue{#1}{#2}{#3}%
  \fi}
\newcommand{\WitnessContinueTwoColumn}[3]{%
  \ifCLASSOPTIONonecolumn\else
    \WitnessContinue{#1}{#2}{#3}%
  \fi}

\subsection{Case 1: s = 5, k = 8, C = 102}
\label{app:upper-5-8}
Here $n=40$.  The following three indexed lists contain 40 matrix rows, 102 additions, and 40 outputs, respectively.

\WitnessLabel{Matrix rows $u:r_u$ (40-bit hexadecimal words).}
\begin{WitnessList}{4}{2}
\WitnessEntry{0:0x1310821180}
\WitnessEntry{1:0x2720042201}
\WitnessEntry{2:0x5c508a5482}
\WitnessEntry{3:0xb8a014a804}
\WitnessEntry{4:0x7141285108}
\WitnessEntry{5:0xe28250a210}
\WitnessEntry{6:0xc404a04420}
\WitnessEntry{7:0x8908418840}
\WitnessEntry{8:0x181b821a81}
\WitnessEntry{9:0x3037043503}
\WitnessEntry{10:0x78748a7086}
\WitnessEntry{11:0xf0e814e00c}
\WitnessEntry{12:0xe1d128c118}
\WitnessEntry{13:0xc3a3508330}
\WitnessEntry{14:0x8646a00660}
\WitnessEntry{15:0x0c8d410dc0}
\WitnessEntry{16:0x2f28072b01}
\WitnessEntry{17:0x5f500f5702}
\WitnessEntry{18:0x9088188404}
\WitnessEntry{19:0x2111300908}
\WitnessEntry{20:0x4222601210}
\WitnessEntry{21:0x8545c02520}
\WitnessEntry{22:0x0b8a814a40}
\WitnessEntry{23:0x1714039580}
\WitnessEntry{24:0x0504800580}
\WitnessEntry{25:0x0a08010a01}
\WitnessEntry{26:0x1014821082}
\WitnessEntry{27:0x2028042004}
\WitnessEntry{28:0x4050084008}
\WitnessEntry{29:0x80a0108010}
\WitnessEntry{30:0x0141200120}
\WitnessEntry{31:0x0282400240}
\WitnessEntry{32:0x2422062101}
\WitnessEntry{33:0x48450d4202}
\WitnessEntry{34:0xb4a81ca404}
\WitnessEntry{35:0x6951384908}
\WitnessEntry{36:0xd2a2709210}
\WitnessEntry{37:0xa444e02420}
\WitnessEntry{38:0x4988c14840}
\WitnessEntry{39:0x9211839080}
\end{WitnessList}

\WitnessLabel{Addition sequence $t:a+b$ (102 definitions).}
\begin{WitnessList}{6}{3}
\WitnessEntry{40:8+32}
\WitnessEntry{41:9+33}
\WitnessEntry{42:10+34}
\WitnessEntry{43:11+35}
\WitnessEntry{44:12+36}
\WitnessEntry{45:13+37}
\WitnessEntry{46:14+38}
\WitnessEntry{47:15+39}
\WitnessEntry{48:24+40}
\WitnessEntry{49:25+41}
\WitnessEntry{50:26+42}
\WitnessEntry{51:27+43}
\WitnessEntry{52:28+44}
\WitnessEntry{53:29+45}
\WitnessEntry{54:30+46}
\WitnessEntry{55:31+47}
\WitnessEntry{56:48+50}
\WitnessEntry{57:51+49}
\WitnessEntry{58:52+56}
\WitnessEntry{59:16+57}
\WitnessEntry{60:17+58}
\WitnessEntry{61:18+53}
\WitnessEntry{62:19+54}
\WitnessEntry{63:20+55}
\WitnessEntry{64:21+48}
\WitnessEntry{65:22+49}
\WitnessEntry{66:23+56}
\WitnessEntry{67:32+59}
\WitnessEntry{68:33+60}
\WitnessEntry{69:34+61}
\WitnessEntry{70:35+62}
\WitnessEntry{71:36+63}
\WitnessEntry{72:37+64}
\WitnessEntry{73:38+65}
\WitnessEntry{74:39+66}
\WitnessEntry{75:69+67}
\WitnessEntry{76:0+59}
\WitnessEntry{77:1+60}
\WitnessEntry{78:2+61}
\WitnessEntry{79:3+62}
\WitnessEntry{80:4+63}
\WitnessEntry{81:5+64}
\WitnessEntry{82:6+65}
\WitnessEntry{83:7+66}
\WitnessEntry{84:83+77}
\WitnessEntry{85:24+83}
\WitnessEntry{86:25+76}
\WitnessEntry{87:26+84}
\WitnessEntry{88:27+78}
\WitnessEntry{89:28+79}
\WitnessEntry{90:29+80}
\WitnessEntry{91:30+81}
\WitnessEntry{92:31+82}
\WitnessEntry{93:68+85}
\WitnessEntry{94:75+86}
\WitnessEntry{95:70+87}
\WitnessEntry{96:71+88}
\WitnessEntry{97:72+89}
\WitnessEntry{98:73+90}
\WitnessEntry{99:74+91}
\WitnessEntry{100:67+92}
\WitnessEntry{101:48+93}
\WitnessEntry{102:49+94}
\WitnessEntry{103:50+95}
\WitnessEntry{104:51+96}
\WitnessEntry{105:52+97}
\WitnessEntry{106:53+98}
\WitnessEntry{107:54+99}
\WitnessEntry{108:55+100}
\WitnessEntry{109:16+93}
\WitnessEntry{110:17+94}
\WitnessEntry{111:18+95}
\WitnessEntry{112:19+96}
\WitnessEntry{113:20+97}
\WitnessEntry{114:21+98}
\WitnessEntry{115:22+99}
\WitnessEntry{116:23+100}
\WitnessEntry{117:76+109}
\WitnessEntry{118:77+110}
\WitnessEntry{119:78+111}
\WitnessEntry{120:79+112}
\WitnessContinueTwoColumn{Addition sequence $t:a+b$ (continued).}{6}{3}
\WitnessEntry{121:80+113}
\WitnessEntry{122:81+114}
\WitnessEntry{123:82+115}
\WitnessEntry{124:83+116}
\WitnessEntry{125:111+109}
\WitnessEntry{126:40+110}
\WitnessEntry{127:41+125}
\WitnessEntry{128:42+112}
\WitnessEntry{129:43+113}
\WitnessEntry{130:44+114}
\WitnessEntry{131:45+115}
\WitnessEntry{132:46+116}
\WitnessEntry{133:47+109}
\WitnessEntry{134:67+126}
\WitnessEntry{135:68+127}
\WitnessEntry{136:69+128}
\WitnessEntry{137:70+129}
\WitnessEntry{138:71+130}
\WitnessEntry{139:72+131}
\WitnessEntry{140:73+132}
\WitnessEntry{141:74+133}
\end{WitnessList}

\WitnessLabel{Outputs $u:o_u$ (40 coordinates).}
\begin{WitnessList}{8}{4}
\WitnessEntry{0:101}
\WitnessEntry{1:102}
\WitnessEntry{2:103}
\WitnessEntry{3:104}
\WitnessEntry{4:105}
\WitnessEntry{5:106}
\WitnessEntry{6:107}
\WitnessEntry{7:108}
\WitnessEntry{8:117}
\WitnessEntry{9:118}
\WitnessEntry{10:119}
\WitnessEntry{11:120}
\WitnessEntry{12:121}
\WitnessEntry{13:122}
\WitnessEntry{14:123}
\WitnessEntry{15:124}
\WitnessEntry{16:134}
\WitnessEntry{17:135}
\WitnessEntry{18:136}
\WitnessEntry{19:137}
\WitnessEntry{20:138}
\WitnessEntry{21:139}
\WitnessEntry{22:140}
\WitnessEntry{23:141}
\WitnessEntry{24:85}
\WitnessEntry{25:86}
\WitnessEntry{26:87}
\WitnessEntry{27:88}
\WitnessEntry{28:89}
\WitnessEntry{29:90}
\WitnessEntry{30:91}
\WitnessEntry{31:92}
\WitnessEntry{32:126}
\WitnessEntry{33:127}
\WitnessEntry{34:128}
\WitnessEntry{35:129}
\WitnessEntry{36:130}
\WitnessEntry{37:131}
\WitnessEntry{38:132}
\WitnessEntry{39:133}
\end{WitnessList}

\subsection{Case 2: s = 7, k = 4, C = 129}
\label{app:upper-7-4}
Here $n=28$.  The following three indexed lists contain 28 matrix rows, 129 additions, and 28 outputs, respectively.

\WitnessLabel{Matrix rows $u:r_u$ (28-bit hexadecimal words).}
\begin{WitnessList}{4}{2}
\WitnessEntry{0:0x12abd13}
\WitnessEntry{1:0x6457a26}
\WitnessEntry{2:0xc9bf54d}
\WitnessEntry{3:0x81d5689}
\WitnessEntry{4:0x373a597}
\WitnessEntry{5:0x2f65b3f}
\WitnessEntry{6:0x4edb76e}
\WitnessEntry{7:0xbb9da4b}
\WitnessEntry{8:0x1132abd}
\WitnessEntry{9:0x626457a}
\WitnessEntry{10:0xc4d9bf5}
\WitnessEntry{11:0x8891d56}
\WitnessEntry{12:0x39773a5}
\WitnessEntry{13:0x23ff65b}
\WitnessEntry{14:0x46eedb7}
\WitnessEntry{15:0xb4bb9da}
\WitnessEntry{16:0x1bd132a}
\WitnessEntry{17:0x67a2645}
\WitnessEntry{18:0xcf54d9b}
\WitnessEntry{19:0x856891d}
\WitnessEntry{20:0x3a59773}
\WitnessEntry{21:0x25b3ff6}
\WitnessEntry{22:0x4b76eed}
\WitnessEntry{23:0xbda4bb9}
\WitnessEntry{24:0x55af371}
\WitnessEntry{25:0xeb5e6f2}
\WitnessEntry{26:0xd7bcde4}
\WitnessEntry{27:0xaad79b8}
\end{WitnessList}

\WitnessLabel{Addition sequence $t:a+b$ (129 definitions).}
\begin{WitnessList}{6}{3}
\WitnessEntry{28:3+23}
\WitnessEntry{29:22+2}
\WitnessEntry{30:21+1}
\WitnessEntry{31:20+0}
\WitnessEntry{32:29+31}
\WitnessEntry{33:32+30}
\WitnessEntry{34:33+28}
\WitnessEntry{35:7+11}
\WitnessEntry{36:10+6}
\WitnessEntry{37:9+5}
\WitnessEntry{38:8+4}
\WitnessEntry{39:36+38}
\WitnessEntry{40:37+39}
\WitnessEntry{41:35+40}
\WitnessEntry{42:15+19}
\WitnessEntry{43:14+18}
\WitnessEntry{44:13+17}
\WitnessEntry{45:12+16}
\WitnessEntry{46:43+45}
\WitnessEntry{47:44+46}
\WitnessEntry{48:42+47}
\WitnessEntry{49:3+42}
\WitnessEntry{50:43+2}
\WitnessEntry{51:44+1}
\WitnessEntry{52:45+0}
\WitnessEntry{53:11+28}
\WitnessEntry{54:29+10}
\WitnessEntry{55:9+30}
\WitnessEntry{56:31+8}
\WitnessEntry{57:35+19}
\WitnessEntry{58:18+36}
\WitnessEntry{59:37+17}
\WitnessEntry{60:38+16}
\WitnessEntry{61:39+49}
\WitnessEntry{62:41+50}
\WitnessEntry{63:40+51}
\WitnessEntry{64:41+36}
\WitnessEntry{65:52+64}
\WitnessEntry{66:61+25}
\WitnessEntry{67:53+46}
\WitnessEntry{68:54+48}
\WitnessEntry{69:47+55}
\WitnessEntry{70:48+56}
\WitnessEntry{71:43+70}
\WitnessEntry{72:67+25}
\WitnessEntry{73:32+57}
\WitnessEntry{74:34+58}
\WitnessEntry{75:59+33}
\WitnessEntry{76:34+29}
\WitnessEntry{77:60+76}
\WitnessEntry{78:73+25}
\WitnessEntry{79:24+68}
\WitnessEntry{80:72+79}
\WitnessEntry{81:57+80}
\WitnessEntry{82:27+58}
\WitnessEntry{83:69+82}
\WitnessEntry{84:59+26}
\WitnessEntry{85:71+84}
\WitnessEntry{86:72+60}
\WitnessEntry{87:78+49}
\WitnessEntry{88:24+87}
\WitnessEntry{89:74+88}
\WitnessEntry{90:75+50}
\WitnessEntry{91:27+90}
\WitnessEntry{92:26+51}
\WitnessEntry{93:77+92}
\WitnessEntry{94:78+52}
\WitnessEntry{95:62+66}
\WitnessEntry{96:53+95}
\WitnessEntry{97:24+96}
\WitnessEntry{98:54+27}
\WitnessEntry{99:63+98}
\WitnessEntry{100:26+65}
\WitnessEntry{101:55+100}
\WitnessEntry{102:56+66}
\WitnessEntry{103:67+99}
\WitnessEntry{104:97+103}
\WitnessEntry{105:68+101}
\WitnessEntry{106:69+102}
\WitnessEntry{107:97+71}
\WitnessEntry{108:91+89}
\WitnessEntry{109:61+108}
\WitnessEntry{110:62+93}
\WitnessEntry{111:94+63}
\WitnessEntry{112:65+89}
\WitnessEntry{113:83+81}
\WitnessEntry{114:73+113}
\WitnessEntry{115:74+85}
\WitnessEntry{116:75+86}
\WitnessEntry{117:81+77}
\WitnessEntry{118:109+97}
\WitnessEntry{119:110+99}
\WitnessEntry{120:111+101}
\WitnessEntry{121:102+112}
\WitnessEntry{122:81+104}
\WitnessEntry{123:105+83}
\WitnessEntry{124:106+85}
\WitnessEntry{125:86+107}
\WitnessEntry{126:114+89}
\WitnessEntry{127:115+91}
\WitnessEntry{128:116+93}
\WitnessEntry{129:117+94}
\WitnessContinueTwoColumn{Addition sequence $t:a+b$ (continued).}{6}{3}
\WitnessEntry{130:25+127}
\WitnessEntry{131:114+130}
\WitnessEntry{132:97+69}
\WitnessEntry{133:123+132}
\WitnessEntry{134:126+133}
\WitnessEntry{135:24+128}
\WitnessEntry{136:115+135}
\WitnessEntry{137:124+99}
\WitnessEntry{138:107+137}
\WitnessEntry{139:125+101}
\WitnessEntry{140:131+136}
\WitnessEntry{141:134+140}
\WitnessEntry{142:27+141}
\WitnessEntry{143:129+142}
\WitnessEntry{144:116+143}
\WitnessEntry{145:134+117}
\WitnessEntry{146:138+145}
\WitnessEntry{147:26+146}
\WitnessEntry{148:126+131}
\WitnessEntry{149:139+148}
\WitnessEntry{150:104+149}
\WitnessEntry{151:138+150}
\WitnessEntry{152:102+140}
\WitnessEntry{153:122+152}
\WitnessEntry{154:139+153}
\WitnessEntry{155:105+154}
\WitnessEntry{156:126+155}
\end{WitnessList}

\WitnessLabel{Outputs $u:o_u$ (28 coordinates).}
\begin{WitnessList}{8}{4}
\WitnessEntry{0:129}
\WitnessEntry{1:128}
\WitnessEntry{2:127}
\WitnessEntry{3:126}
\WitnessEntry{4:117}
\WitnessEntry{5:116}
\WitnessEntry{6:115}
\WitnessEntry{7:114}
\WitnessEntry{8:125}
\WitnessEntry{9:124}
\WitnessEntry{10:123}
\WitnessEntry{11:122}
\WitnessEntry{12:107}
\WitnessEntry{13:106}
\WitnessEntry{14:105}
\WitnessEntry{15:104}
\WitnessEntry{16:121}
\WitnessEntry{17:120}
\WitnessEntry{18:119}
\WitnessEntry{19:118}
\WitnessEntry{20:112}
\WitnessEntry{21:111}
\WitnessEntry{22:110}
\WitnessEntry{23:109}
\WitnessEntry{24:156}
\WitnessEntry{25:151}
\WitnessEntry{26:147}
\WitnessEntry{27:144}
\end{WitnessList}

\subsection{Case 3: s = 7, k = 8, C = 206}
\label{app:upper-7-8}
Here $n=56$.  The following three indexed lists contain 56 matrix rows, 206 additions, and 56 outputs, respectively.

\WitnessLabel{Matrix rows $u:r_u$ (56-bit hexadecimal words).}
\begin{WitnessList}{4}{2}
\WitnessEntry{0:0x80260b12211640}
\WitnessEntry{1:0x04095d2014f620}
\WitnessEntry{2:0x02f20f9a3c8207}
\WitnessEntry{3:0x4c684abebd58a7}
\WitnessEntry{4:0x10c0e00182a910}
\WitnessEntry{5:0x684571def0358f}
\WitnessEntry{6:0x6015f45eda608d}
\WitnessEntry{7:0x011bb00ec8b181}
\WitnessEntry{8:0x6ac5f9dcf630be}
\WitnessEntry{9:0x93be47dab80687}
\WitnessEntry{10:0xb4470c16184405}
\WitnessEntry{11:0x2fc268bffc52af}
\WitnessEntry{12:0x3cf17011088801}
\WitnessEntry{13:0xe399757ef8218f}
\WitnessEntry{14:0x955ec48e980985}
\WitnessEntry{15:0x66ab572811f044}
\WitnessEntry{16:0x3c0319d2a9b0e3}
\WitnessEntry{17:0xb452a56ef0809e}
\WitnessEntry{18:0x95366ebbe440ea}
\WitnessEntry{19:0x933bdd4d6608bb}
\WitnessEntry{20:0x238ad53416a136}
\WitnessEntry{21:0x899c4e585db6ed}
\WitnessEntry{22:0x66b062858312d8}
\WitnessEntry{23:0x70c83fef210cc4}
\WitnessEntry{24:0x7ef71e40049764}
\WitnessEntry{25:0xf4569c1cb0f584}
\WitnessEntry{26:0xdd3ec394e08b82}
\WitnessEntry{27:0x8fd13de0467928}
\WitnessEntry{28:0x2db1f721035954}
\WitnessEntry{29:0x36437a13899e41}
\WitnessEntry{30:0xfbbb33c464660a}
\WitnessEntry{31:0xe2aacf60066475}
\WitnessEntry{32:0xa348cdc326b53a}
\WitnessEntry{33:0x99056cadc41eaa}
\WitnessEntry{34:0xde60257f70e98e}
\WitnessEntry{35:0x391ad4961c4734}
\WitnessEntry{36:0x751111fab976c3}
\WitnessEntry{37:0x6784e778438378}
\WitnessEntry{38:0xa6b242ce9a2bd0}
\WitnessEntry{39:0x98983dfb174921}
\WitnessEntry{40:0x632b1001084881}
\WitnessEntry{41:0x83a4022011c040}
\WitnessEntry{42:0x5454640e98058d}
\WitnessEntry{43:0xd82c4d9ab803a7}
\WitnessEntry{44:0x915880401b3010}
\WitnessEntry{45:0xec466d9eedb0af}
\WitnessEntry{46:0xe989e55ef8229f}
\WitnessEntry{47:0x2ed30512180c07}
\WitnessEntry{48:0x8beed29e05d571}
\WitnessEntry{49:0x3db76bf906eb65}
\WitnessEntry{50:0x44f424ff50ad8c}
\WitnessEntry{51:0xe8dac5e322b31a}
\WitnessEntry{52:0x580f4ced8417a2}
\WitnessEntry{53:0x43bd16de8adbd4}
\WitnessEntry{54:0x6d94677941a268}
\WitnessEntry{55:0x2acb51fe39fe43}
\end{WitnessList}

\WitnessLabel{Addition sequence $t:a+b$ (206 definitions).}
\begin{WitnessList}{6}{3}
\WitnessEntry{56:27+15}
\WitnessEntry{57:25+12}
\WitnessEntry{58:13+24}
\WitnessEntry{59:29+9}
\WitnessEntry{60:30+8}
\WitnessEntry{61:10+31}
\WitnessEntry{62:11+26}
\WitnessEntry{63:14+28}
\WitnessEntry{64:44+51}
\WitnessEntry{65:54+41}
\WitnessEntry{66:49+47}
\WitnessEntry{67:43+48}
\WitnessEntry{68:42+55}
\WitnessEntry{69:52+46}
\WitnessEntry{70:50+40}
\WitnessEntry{71:53+45}
\WitnessEntry{72:66+64}
\WitnessEntry{73:72+68}
\WitnessEntry{74:65+67}
\WitnessEntry{75:15+69}
\WitnessEntry{76:74+75}
\WitnessEntry{77:38+76}
\WitnessEntry{78:72+77}
\WitnessEntry{79:34+73}
\WitnessEntry{80:69+79}
\WitnessEntry{81:12+80}
\WitnessEntry{82:13+70}
\WitnessEntry{83:36+82}
\WitnessEntry{84:9+71}
\WitnessEntry{85:33+84}
\WitnessEntry{86:8+64}
\WitnessEntry{87:39+86}
\WitnessEntry{88:65+10}
\WitnessEntry{89:35+88}
\WitnessEntry{90:72+89}
\WitnessEntry{91:74+11}
\WitnessEntry{92:37+91}
\WitnessEntry{93:73+14}
\WitnessEntry{94:32+93}
\WitnessEntry{95:78+83}
\WitnessEntry{96:81+95}
\WitnessEntry{97:20+96}
\WitnessEntry{98:2+97}
\WitnessEntry{99:95+19}
\WitnessEntry{100:87+17}
\WitnessEntry{101:18+90}
\WitnessEntry{102:22+92}
\WitnessEntry{103:94+21}
\WitnessEntry{104:78+23}
\WitnessEntry{105:16+85}
\WitnessEntry{106:98+6}
\WitnessEntry{107:105+106}
\WitnessEntry{108:0+99}
\WitnessEntry{109:107+108}
\WitnessEntry{110:100+4}
\WitnessEntry{111:5+101}
\WitnessEntry{112:3+102}
\WitnessEntry{113:103+1}
\WitnessEntry{114:104+7}
\WitnessEntry{115:110+108}
\WitnessContinueTwoColumn{Addition sequence $t:a+b$ (continued).}{6}{3}
\WitnessEntry{116:111+27}
\WitnessEntry{117:107+116}
\WitnessEntry{118:25+111}
\WitnessEntry{119:115+118}
\WitnessEntry{120:112+24}
\WitnessEntry{121:113+29}
\WitnessEntry{122:114+30}
\WitnessEntry{123:31+98}
\WitnessEntry{124:109+26}
\WitnessEntry{125:115+28}
\WitnessEntry{126:51+109}
\WitnessEntry{127:54+107}
\WitnessEntry{128:49+110}
\WitnessEntry{129:48+111}
\WitnessEntry{130:55+112}
\WitnessEntry{131:113+52}
\WitnessEntry{132:114+50}
\WitnessEntry{133:53+98}
\WitnessEntry{134:56+126}
\WitnessEntry{135:127+57}
\WitnessEntry{136:128+58}
\WitnessEntry{137:129+59}
\WitnessEntry{138:130+60}
\WitnessEntry{139:61+131}
\WitnessContinueOneColumn{Addition sequence $t:a+b$ (continued).}{6}{3}
\WitnessEntry{140:132+62}
\WitnessEntry{141:133+63}
\WitnessEntry{142:141+135}
\WitnessEntry{143:142+139}
\WitnessEntry{144:134+143}
\WitnessEntry{145:144+140}
\WitnessEntry{146:81+145}
\WitnessEntry{147:94+137}
\WitnessEntry{148:146+138}
\WitnessEntry{149:78+148}
\WitnessEntry{150:146+147}
\WitnessEntry{151:139+145}
\WitnessEntry{152:138+83}
\WitnessEntry{153:151+152}
\WitnessEntry{154:85+144}
\WitnessEntry{155:151+141}
\WitnessEntry{156:87+155}
\WitnessEntry{157:90+142}
\WitnessEntry{158:136+92}
\WitnessEntry{159:147+117}
\WitnessEntry{160:149+119}
\WitnessEntry{161:120+150}
\WitnessEntry{162:121+153}
\WitnessEntry{163:154+122}
\WitnessEntry{164:156+123}
\WitnessEntry{165:124+157}
\WitnessEntry{166:158+125}
\WitnessEntry{167:159+64}
\WitnessEntry{168:65+160}
\WitnessEntry{169:66+161}
\WitnessEntry{170:162+67}
\WitnessEntry{171:163+68}
\WitnessEntry{172:164+69}
\WitnessEntry{173:70+165}
\WitnessEntry{174:166+71}
\WitnessEntry{175:167+20}
\WitnessEntry{176:19+168}
\WitnessEntry{177:16+169}
\WitnessEntry{178:170+17}
\WitnessEntry{179:18+171}
\WitnessEntry{180:22+172}
\WitnessEntry{181:21+173}
\WitnessEntry{182:23+174}
\WitnessEntry{183:56+175}
\WitnessEntry{184:178+59}
\WitnessEntry{185:60+179}
\WitnessEntry{186:180+61}
\WitnessEntry{187:181+62}
\WitnessEntry{188:63+182}
\WitnessEntry{189:183+58}
\WitnessEntry{190:177+189}
\WitnessEntry{191:176+57}
\WitnessEntry{192:190+191}
\WitnessEntry{193:38+192}
\WitnessEntry{194:34+190}
\WitnessEntry{195:184+36}
\WitnessEntry{196:185+33}
\WitnessEntry{197:186+39}
\WitnessEntry{198:187+35}
\WitnessEntry{199:37+188}
\WitnessEntry{200:183+32}
\WitnessEntry{201:166+160}
\WitnessEntry{202:193+195}
\WitnessEntry{203:202+194}
\WitnessEntry{204:165+203}
\WitnessEntry{205:159+202}
\WitnessEntry{206:201+205}
\WitnessEntry{207:196+160}
\WitnessEntry{208:165+207}
\WitnessEntry{209:159+208}
\WitnessEntry{210:197+201}
\WitnessEntry{211:161+198}
\WitnessEntry{212:199+162}
\WitnessEntry{213:163+200}
\WitnessEntry{214:164+193}
\WitnessEntry{215:122+182}
\WitnessEntry{216:120+117}
\WitnessEntry{217:213+140}
\WitnessEntry{218:136+209}
\WitnessEntry{219:141+214}
\WitnessEntry{220:211+138}
\WitnessEntry{221:137+210}
\WitnessEntry{222:212+139}
\WitnessEntry{223:206+135}
\WitnessEntry{224:204+134}
\WitnessEntry{225:131+198}
\WitnessEntry{226:195+128}
\WitnessEntry{227:194+127}
\WitnessEntry{228:193+126}
\WitnessEntry{229:196+129}
\WitnessEntry{230:197+130}
\WitnessEntry{231:200+133}
\WitnessEntry{232:132+199}
\WitnessEntry{233:192+147}
\WitnessEntry{234:185+153}
\WitnessEntry{235:188+157}
\WitnessEntry{236:158+183}
\WitnessEntry{237:184+150}
\WitnessEntry{238:154+186}
\WitnessEntry{239:156+187}
\WitnessEntry{240:149+190}
\WitnessEntry{241:181+175}
\WitnessEntry{242:215+241}
\WitnessEntry{243:123+242}
\WitnessEntry{244:180+119}
\WitnessEntry{245:216+244}
\WitnessEntry{246:216+215}
\WitnessEntry{247:119+181}
\WitnessEntry{248:121+247}
\WitnessEntry{249:176+123}
\WitnessEntry{250:182+249}
\WitnessEntry{251:124+177}
\WitnessEntry{252:125+178}
\WitnessEntry{253:179+117}
\WitnessEntry{254:102+156}
\WitnessEntry{255:153+100}
\WitnessEntry{256:149+99}
\WitnessEntry{257:104+158}
\WitnessEntry{258:105+150}
\WitnessEntry{259:101+154}
\WitnessEntry{260:97+147}
\WitnessEntry{261:157+103}
\end{WitnessList}

\WitnessLabel{Outputs $u:o_u$ (56 coordinates).}
\begin{WitnessList}{8}{4}
\WitnessEntry{0:261}
\WitnessEntry{1:260}
\WitnessEntry{2:259}
\WitnessEntry{3:258}
\WitnessEntry{4:257}
\WitnessEntry{5:256}
\WitnessEntry{6:255}
\WitnessEntry{7:254}
\WitnessEntry{8:168}
\WitnessEntry{9:171}
\WitnessEntry{10:173}
\WitnessEntry{11:169}
\WitnessEntry{12:174}
\WitnessEntry{13:170}
\WitnessEntry{14:172}
\WitnessEntry{15:167}
\WitnessEntry{16:253}
\WitnessEntry{17:252}
\WitnessEntry{18:251}
\WitnessEntry{19:250}
\WitnessEntry{20:248}
\WitnessEntry{21:246}
\WitnessEntry{22:245}
\WitnessEntry{23:243}
\WitnessEntry{24:240}
\WitnessEntry{25:239}
\WitnessEntry{26:238}
\WitnessEntry{27:237}
\WitnessEntry{28:236}
\WitnessEntry{29:235}
\WitnessEntry{30:234}
\WitnessEntry{31:233}
\WitnessEntry{32:210}
\WitnessEntry{33:211}
\WitnessEntry{34:212}
\WitnessEntry{35:204}
\WitnessEntry{36:213}
\WitnessEntry{37:209}
\WitnessEntry{38:214}
\WitnessEntry{39:206}
\WitnessEntry{40:232}
\WitnessEntry{41:231}
\WitnessEntry{42:230}
\WitnessEntry{43:229}
\WitnessEntry{44:228}
\WitnessEntry{45:227}
\WitnessEntry{46:226}
\WitnessEntry{47:225}
\WitnessEntry{48:224}
\WitnessEntry{49:223}
\WitnessEntry{50:222}
\WitnessEntry{51:221}
\WitnessEntry{52:220}
\WitnessEntry{53:219}
\WitnessEntry{54:218}
\WitnessEntry{55:217}
\end{WitnessList}

\subsection{Case 4: s = 8, k = 4, C = 166}
\label{app:upper-8-4}
Here $n=32$.  The following three indexed lists contain 32 matrix rows, 166 additions, and 32 outputs, respectively.

\WitnessLabel{Matrix rows $u:r_u$ (32-bit hexadecimal words).}
\begin{WitnessList}{4}{2}
\WitnessEntry{0:0x112abd13}
\WitnessEntry{1:0x26457a26}
\WitnessEntry{2:0x4c9bf54d}
\WitnessEntry{3:0x881d5689}
\WitnessEntry{4:0x1373a597}
\WitnessEntry{5:0x22f65b3f}
\WitnessContinueTwoColumn{Matrix rows $u:r_u$ (continued).}{4}{2}
\WitnessEntry{6:0x44edb76e}
\WitnessEntry{7:0x8bb9da4b}
\WitnessEntry{8:0xc1132abd}
\WitnessEntry{9:0x8626457a}
\WitnessEntry{10:0x1c4d9bf5}
\WitnessEntry{11:0xe8891d56}
\WitnessEntry{12:0x839773a5}
\WitnessEntry{13:0x123ff65b}
\WitnessEntry{14:0x246eedb7}
\WitnessEntry{15:0xcb4bb9da}
\WitnessEntry{16:0xb1bd132a}
\WitnessEntry{17:0x767a2645}
\WitnessEntry{18:0xfcf54d9b}
\WitnessEntry{19:0x5856891d}
\WitnessEntry{20:0x53a59773}
\WitnessEntry{21:0xb25b3ff6}
\WitnessEntry{22:0x74b76eed}
\WitnessEntry{23:0xabda4bb9}
\WitnessEntry{24:0xe55af371}
\WitnessEntry{25:0xceb5e6f2}
\WitnessEntry{26:0x8d7bcde4}
\WitnessEntry{27:0xfaad79b8}
\WitnessEntry{28:0xb49f4a18}
\WitnessEntry{29:0x45f3715a}
\WitnessEntry{30:0x3dcde47b}
\WitnessEntry{31:0xe6d86794}
\end{WitnessList}

\WitnessLabel{Addition sequence $t:a+b$ (166 definitions).}
\begin{WitnessList}{6}{3}
\WitnessEntry{32:29+30}
\WitnessEntry{33:30+31}
\WitnessEntry{34:33+11}
\WitnessEntry{35:29+16}
\WitnessEntry{36:18+28}
\WitnessEntry{37:33+36}
\WitnessEntry{38:24+29}
\WitnessEntry{39:25+33}
\WitnessEntry{40:31+26}
\WitnessEntry{41:27+28}
\WitnessEntry{42:23+3}
\WitnessEntry{43:22+2}
\WitnessEntry{44:21+1}
\WitnessEntry{45:0+20}
\WitnessEntry{46:43+45}
\WitnessEntry{47:44+46}
\WitnessEntry{48:47+42}
\WitnessEntry{49:7+11}
\WitnessEntry{50:6+10}
\WitnessEntry{51:5+9}
\WitnessEntry{52:8+4}
\WitnessEntry{53:50+52}
\WitnessEntry{54:53+51}
\WitnessEntry{55:49+54}
\WitnessEntry{56:29+19}
\WitnessEntry{57:15+56}
\WitnessEntry{58:29+36}
\WitnessEntry{59:14+58}
\WitnessEntry{60:31+28}
\WitnessEntry{61:13+60}
\WitnessEntry{62:17+61}
\WitnessEntry{63:32+35}
\WitnessEntry{64:12+63}
\WitnessEntry{65:59+64}
\WitnessEntry{66:62+65}
\WitnessEntry{67:57+66}
\WitnessEntry{68:3+57}
\WitnessEntry{69:31+68}
\WitnessEntry{70:30+2}
\WitnessEntry{71:59+70}
\WitnessEntry{72:29+62}
\WitnessEntry{73:1+72}
\WitnessEntry{74:64+0}
\WitnessEntry{75:28+74}
\WitnessEntry{76:34+42}
\WitnessEntry{77:29+10}
\WitnessEntry{78:43+77}
\WitnessEntry{79:44+9}
\WitnessEntry{80:28+79}
\WitnessEntry{81:8+31}
\WitnessEntry{82:45+81}
\WitnessEntry{83:49+19}
\WitnessEntry{84:60+83}
\WitnessEntry{85:50+37}
\WitnessEntry{86:32+17}
\WitnessEntry{87:51+86}
\WitnessEntry{88:52+35}
\WitnessEntry{89:28+88}
\WitnessEntry{90:69+53}
\WitnessEntry{91:71+55}
\WitnessEntry{92:73+54}
\WitnessEntry{93:55+50}
\WitnessEntry{94:75+93}
\WitnessEntry{95:39+90}
\WitnessEntry{96:76+65}
\WitnessEntry{97:78+67}
\WitnessEntry{98:80+66}
\WitnessEntry{99:82+59}
\WitnessEntry{100:67+99}
\WitnessEntry{101:39+96}
\WitnessEntry{102:46+84}
\WitnessEntry{103:48+85}
\WitnessEntry{104:87+47}
\WitnessEntry{105:89+48}
\WitnessEntry{106:43+105}
\WitnessEntry{107:102+39}
\WitnessEntry{108:101+97}
\WitnessEntry{109:84+108}
\WitnessEntry{110:38+109}
\WitnessEntry{111:41+85}
\WitnessEntry{112:98+111}
\WitnessEntry{113:40+100}
\WitnessEntry{114:87+113}
\WitnessEntry{115:101+89}
\WitnessEntry{116:107+38}
\WitnessEntry{117:69+116}
\WitnessEntry{118:117+103}
\WitnessEntry{119:71+104}
\WitnessEntry{120:119+41}
\WitnessEntry{121:73+106}
\WitnessEntry{122:40+121}
\WitnessEntry{123:107+75}
\WitnessEntry{124:95+38}
\WitnessEntry{125:76+91}
\WitnessEntry{126:124+125}
\WitnessEntry{127:41+92}
\WitnessEntry{128:78+127}
\WitnessEntry{129:94+80}
\WitnessEntry{130:40+129}
\WitnessEntry{131:95+82}
\WitnessEntry{132:96+126}
\WitnessEntry{133:128+132}
\WitnessEntry{134:130+97}
\WitnessEntry{135:131+98}
\WitnessEntry{136:100+126}
\WitnessEntry{137:90+120}
\WitnessEntry{138:118+137}
\WitnessEntry{139:122+91}
\WitnessEntry{140:92+123}
\WitnessEntry{141:94+118}
\WitnessEntry{142:112+102}
\WitnessEntry{143:110+142}
\WitnessEntry{144:114+103}
\WitnessEntry{145:115+104}
\WitnessEntry{146:106+110}
\WitnessEntry{147:110+133}
\WitnessEntry{148:112+134}
\WitnessEntry{149:135+114}
\WitnessEntry{150:136+115}
\WitnessEntry{151:118+143}
\WitnessEntry{152:144+120}
\WitnessEntry{153:122+145}
\WitnessEntry{154:146+123}
\WitnessEntry{155:98+126}
\WitnessEntry{156:148+155}
\WitnessEntry{157:151+156}
\WitnessEntry{158:149+136}
\WitnessEntry{159:150+130}
\WitnessEntry{160:159+147}
\WitnessEntry{161:138+153}
\WitnessEntry{162:124+161}
\WitnessEntry{163:40+157}
\WitnessEntry{164:158+163}
\WitnessEntry{165:7+117}
\WitnessEntry{166:4+165}
\WitnessEntry{167:164+166}
\WitnessEntry{168:110+167}
\WitnessEntry{169:119+34}
\WitnessEntry{170:15+169}
\WitnessEntry{171:160+170}
\WitnessEntry{172:30+25}
\WitnessEntry{173:84+172}
\WitnessEntry{174:10+173}
\WitnessEntry{175:157+174}
\WitnessEntry{176:4+45}
\WitnessEntry{177:130+176}
\WitnessEntry{178:107+177}
\WitnessEntry{179:145+178}
\WitnessEntry{180:41+154}
\WitnessEntry{181:162+180}
\WitnessEntry{182:156+181}
\WitnessEntry{183:145+182}
\WitnessEntry{184:146+164}
\WitnessEntry{185:128+184}
\WitnessEntry{186:132+118}
\WitnessEntry{187:39+186}
\WitnessEntry{188:159+187}
\WitnessEntry{189:152+188}
\WitnessEntry{190:158+189}
\WitnessEntry{191:131+134}
\WitnessEntry{192:162+191}
\WitnessEntry{193:160+192}
\WitnessEntry{194:138+126}
\WitnessEntry{195:128+139}
\WitnessEntry{196:140+130}
\WitnessEntry{197:141+131}
\end{WitnessList}

\WitnessLabel{Outputs $u:o_u$ (32 coordinates).}
\begin{WitnessList}{8}{4}
\WitnessEntry{0:154}
\WitnessEntry{1:153}
\WitnessEntry{2:152}
\WitnessEntry{3:151}
\WitnessEntry{4:146}
\WitnessEntry{5:145}
\WitnessEntry{6:144}
\WitnessEntry{7:143}
\WitnessEntry{8:150}
\WitnessEntry{9:149}
\WitnessEntry{10:148}
\WitnessEntry{11:147}
\WitnessEntry{12:136}
\WitnessEntry{13:135}
\WitnessEntry{14:134}
\WitnessEntry{15:133}
\WitnessContinueTwoColumn{Outputs $u:o_u$ (continued).}{8}{4}
\WitnessEntry{16:197}
\WitnessEntry{17:196}
\WitnessEntry{18:195}
\WitnessEntry{19:194}
\WitnessEntry{20:141}
\WitnessEntry{21:140}
\WitnessEntry{22:139}
\WitnessEntry{23:138}
\WitnessEntry{24:193}
\WitnessEntry{25:190}
\WitnessEntry{26:185}
\WitnessEntry{27:183}
\WitnessEntry{28:179}
\WitnessEntry{29:175}
\WitnessEntry{30:171}
\WitnessEntry{31:168}
\end{WitnessList}

\section*{Acknowledgment}
OpenAI ChatGPT and Codex were used during the preparation of this article to assist with manuscript organization and revision, the exploration of mathematical arguments, and the development of verification code. The authors independently verified all proofs and numerical results and take full responsibility for the content of the article.

\bibliographystyle{IEEEtran}
\bibliography{references}

\end{document}